\documentclass[12pt,letterpaper]{article}
\usepackage[T1]{fontenc}
\usepackage[utf8]{inputenc}
\usepackage{lmodern}
\usepackage[margin=1in]{geometry}
\usepackage{microtype}
\UseMicrotypeSet[protrusion]{basicmath}
\usepackage{parskip}
\usepackage{amsmath,amssymb,amsthm,bm}
\usepackage{graphicx,booktabs,array}
\usepackage{float,algorithm,algpseudocode}
\usepackage{placeins,caption}
\usepackage{natbib}
\usepackage{titlesec}
\usepackage[dvipsnames]{xcolor}
\PassOptionsToPackage{hyphens}{url}
\usepackage{xurl}
\usepackage{hyperref}
\usepackage{bookmark}
\hypersetup{
  pdftitle={Structured Experimental Design for Bayesian Shapley Value Estimation},
  pdfauthor={Zheng Zhou; Robert Mee; Yongdao Zhou; Wei Zheng},
  pdfkeywords={Active learning; Coalition sampling; Gaussian process; Uncertainty quantification},
  colorlinks=true,
  linkcolor={blue},
  filecolor={Maroon},
  citecolor={Blue},
  urlcolor={Blue},
  pdfcreator={LaTeX}}

\renewenvironment{abstract}
  {\par\begingroup\normalsize\centering\textbf{\abstractname}\par\endgroup
   \normalsize\noindent\ignorespaces}
  {\par\medskip}

\titleformat{\paragraph}[block]{\normalfont\normalsize\bfseries\raggedright}{}{0pt}{}

\newcommand{\alttext}[1]{%
  \par\smallskip\begingroup\small\raggedright
  \noindent\textit{Alt text:} #1\par\endgroup}
\titleformat{\section}{\normalfont\Large\bfseries\raggedright}{\thesection}{1em}{}
\titleformat{\subsection}{\normalfont\large\bfseries\raggedright}{\thesubsection}{1em}{}
\newtheorem{proposition}{Proposition}
\newtheorem{corollary}{Corollary}
\newtheorem{theorem}{Theorem}
\newtheorem{remark}{Remark}
\newtheorem{lemma}{Lemma}
\newtheorem{example}{Example}
\newtheorem{definition}{Definition}

\begin{document}
\pdfbookmark[0]{Main paper}{main.start}
\begin{center}\setlength{\parskip}{1pt}
{\LARGE\bfseries Structured Experimental Design for\\[0.12em] Bayesian Shapley Value Estimation\par}
\bigskip
{\large Zheng Zhou$^{1}$, Robert Mee$^{2}$, Yongdao Zhou$^{3,*}$, and Wei Zheng$^{2,*}$\par}
\medskip
\small
$^{1}$Department of Statistics and Data Science,\\
Beijing University of Technology, Beijing 100124, China\par
\medskip
$^{2}$Department of Business Analytics and Statistics,\\
University of Tennessee, Knoxville, TN 37996, USA\par
\medskip
$^{3}$NITFID, School of Statistics and Data Science,\\
Nankai University, Tianjin 300071, China\par
\medskip
$^{*}$Corresponding authors:\\
Yongdao Zhou (\href{mailto:ydzhou@nankai.edu.cn}{ydzhou@nankai.edu.cn})\\
Wei Zheng (\href{mailto:wzheng9@utk.edu}{wzheng9@utk.edu})
\end{center}

\begin{abstract}
Shapley values help explain machine learning predictions and assess the value of training data. Exact computation generally requires evaluating exponentially many coalitions. When only a small fraction can be evaluated, which coalitions should we choose to estimate each player's contribution accurately? We propose Active Bayesian Cyclic Design for Shapley estimation (ABCDS). We model coalition values using a Gaussian process with an additive mean. The resulting joint posterior of the Shapley values provides point estimates and credible intervals for all players. As observations accumulate, we periodically reestimate the correlation parameter and use the updated posterior to select the next batch of coalitions. We form each candidate batch by cyclically relabeling the players in one coalition. Given the current fit, each batch reduces the posterior variance of every player's Shapley value by the same amount. We therefore select the batch that most reduces this variance for any one player. For games with bounded departures from additivity, this choice also minimizes the one-step worst-case absolute error across players. Kernel symmetry and the cyclic design substantially reduce the computational cost of batch selection and posterior inference. Numerical studies demonstrate gains in estimation accuracy and computational efficiency.
\end{abstract}
\noindent\textit{Keywords:} Active learning; Coalition sampling; Gaussian process; Uncertainty quantification.

\section{Introduction}\label{sec-intro}
As machine-learning models become increasingly complex, understanding how individual features contribute to their predictions has become an important problem. Consider a model that predicts house prices using various features, including ZIP code and neighborhood. The additional information provided by ZIP code may be substantial when little is known about the location of a house, but limited when its neighborhood is already known. Thus, the contribution of a feature depends on which other features are present. A similar difficulty arises in assessing the value of individual training observations. An observation may substantially improve predictive performance when it provides information poorly represented in the existing training data, but contribute little when many similar observations are already available.

Cooperative game theory provides a common framework for these two problems. Individual features or training observations are viewed as players, and a subset of players forms a coalition. The coalition value represents the outcome achieved collectively by its members. The Shapley value \citep{S1953} measures each player's contribution by averaging its marginal contribution over all possible orders in which the players join the coalition. In the housing example, imagine revealing the features of a house one at a time. The change in the predicted price when we reveal the ZIP code is its marginal contribution in that order. In half of all orders the neighborhood is already known at that point, and in the other half it is not. The Shapley value gives these two situations equal weight. Its intuitive interpretation and axiomatic foundation have made the Shapley value a popular tool in machine learning \citep{RWB2022}.

What the Shapley values tell us depends on how we define the coalition value. In local feature attribution, we explain an individual prediction \citep{SK2014,LL2017}. To predict a house price from a subset of features, we must decide how to handle the remaining features. This choice matters particularly when features are related \citep{SN2020,AJL2021}. For global feature importance, we might instead ask how much ZIP code improves predictive accuracy across houses or how much of the variation in predicted prices it explains \citep{O2014,SNS2016}. In data valuation, we typically train a model on the observations in a coalition and use its test performance as the coalition value \citep{GZ2019,Jia2019}. The resulting Shapley values help identify informative observations and flag poor-quality data. We can assess entire data sources in the same way by treating each source as a player.

The computational challenge arises directly from the definition of the Shapley value. Any subset of the other players can precede a given player in some order. For each such subset, we need to compare its value before and after the player joins. Thus, in a general game with $d$ players, computing even a single Shapley value exactly requires the values of all $2^d$ coalitions. With just 20 players, this amounts to more than a million coalitions. In data valuation, each evaluation may require training a model from scratch. When we can afford to evaluate only a small fraction of the coalitions, which ones should we choose, and how precisely can we estimate each player's contribution?

One approach is to average marginal contributions over randomly sampled orders of the players \citep{CGT2009}. In data valuation, we can save model fits by stopping once predictive performance approaches that of the model trained on all the data \citep{GZ2019}. KernelSHAP estimates contributions by fitting a weighted regression of coalition values on indicators of player membership \citep{LL2017}. In this framework, \citet{CL2021} develop an unbiased estimator, variance reduction techniques, and uncertainty estimates.

For a fixed budget, the accuracy of these estimates depends in part on how we choose the orders or coalitions. \citet{YZFLZ2024} use order-of-addition designs to select permutations, while \citet{MCFH2022} study kernel herding and sequential Bayesian quadrature on the space of permutations. Working directly with coalitions, \citet{ZMHZ2026} treat each player's presence or absence as a two-level factor. This connects Shapley values to factorial effects and allows coalitions to be selected through fractional factorial designs.

A design fixed in advance cannot use what the first few evaluations reveal about the game. For example, we may learn that coalitions differing by only a few players tend to have similar values. A probabilistic model can use such information to predict unevaluated coalition values and guide further sampling \citep{SWN2003,BOGOS2019}. In model explanation, \citet{SHSL2021} use Bayesian versions of LIME and KernelSHAP to quantify uncertainty and select additional evaluations. \citet{CMS2023} show how predictive uncertainty in a Gaussian process model carries over to Shapley explanations.

How much would evaluating a particular coalition tell us about the players' contributions? \citet{RFM2026} address this question in ShaplEIG by modeling coalition values with a Gaussian process. At each step, they select the coalition with the largest expected information gain about the Shapley values. The product structure of their Hamming kernel allows them to express sums over exponentially many coalitions in terms of elementary symmetric polynomials, making exact posterior calculations possible in polynomial time.

Even so, selecting coalitions one at a time can be costly. The original implementation of ShaplEIG factors the growing covariance matrix at each step. Over $n$ evaluations, these factorizations alone require $O(n^4)$ operations, limiting the use of ShaplEIG at larger budgets. Moreover, even a design that substantially reduces overall posterior uncertainty may yield much less precise estimates for some players than for others, raising concerns about fairness.

In this paper, we propose Active Bayesian Cyclic Design for Shapley estimation (ABCDS). Using the joint posterior of the Shapley values, we select a batch of $d$ coalitions at each step. This reduces the number of times we need to update the model and compare candidates. Choosing the coalitions jointly also allows us to balance precision across players. In our cyclic designs, reducing the average posterior variance reduces the variance for every player by the same amount.

Our model builds on the factorial representation, which expresses any coalition value function as a sum of an intercept, main effects, and interactions. We include the intercept and main effects in an additive mean, so that each player has a baseline contribution common to all coalitions it can join. A Gaussian process models departures from additivity, including interactions among players. For an additive game, the posterior mean recovers the Shapley values exactly. More generally, the joint posterior accounts for uncertainty in estimating the main effects and allows us to construct credible intervals and compare players.

The model also suggests how to balance precision across players. The correlation between two coalitions depends only on how many players belong to exactly one of them. Relabeling the players therefore leaves the correlation structure unchanged. For fixed covariance parameters, posterior variances depend only on which coalitions we evaluate. Thus, if the design looks the same from the perspective of every player, all players' Shapley values must have the same posterior variance. To construct such a design, we arrange the players in a fixed circular order. Starting with one coalition, we replace each member by the next player in that order. Repeating this step until we return to the starting coalition gives one batch. Since we use the same order for every batch, shifting all players one position leaves the entire design unchanged. Repeated shifts can move any player into the position of any other. We can therefore compare candidate batches using a single measure of precision, the common posterior variance.

Starting from an initial cyclic design, ABCDS selects the candidate batch that most reduces this variance. We periodically reestimate the correlation parameter from the observed coalition values to guide subsequent choices. Among the candidates, the batch with the smallest common variance also minimizes the worst-case absolute error at the next step. Here we fix the current correlation parameter and take the worst case over all players and all games that agree with the observations and have bounded departures from additivity.

A direct calculation of the posterior variance for even one candidate batch involves sums over all $2^d$ coalitions. For a fixed mean function, we show that a table of just $d$ numbers determines the cross-covariances between all $d$ Shapley values and all $2^d$ coalition values. The efficiency axiom relates the entries for successive coalition sizes, allowing us to compute the table recursively in $O(d)$ operations. The same table gives the prior covariance of the Shapley values. This argument requires no product structure and applies to the nonseparable Mat\'ern kernel used here.

The cyclic structure also reduces the cost of updating the posterior as the design grows. Applying a Fourier transform to both the observations and the Shapley vector separates the calculation into $d$ smaller blocks. A batch of $d$ coalitions adds just one observation to each block, so we can reuse earlier calculations when comparing candidate batches. Under the conditions in Section~\ref{subsec:active_learning}, ABCDS selects all batches, fits the model, and computes the joint posterior in $O(nd+n^3/d^2)$ operations for $n$ evaluations. The second term corresponds to a single factorization of the final covariance blocks.

We compare ABCDS with six existing methods in four games with 20 players each. With 382 coalition evaluations per run, ABCDS has the lowest mean absolute error in three games and the second lowest in the fourth. Among the methods that provide intervals, ABCDS has the lowest mean interval score, a measure of both coverage and width, in all four games. In our timing study, batch selection and posterior inference together took less than a tenth of a second per run on average in each game. In 45 of 50 repetitions of a breast cancer classification study, ABCDS identifies the same ten most influential features as the reference analysis. In a study of handwritten digits, ABCDS reduces mean absolute error by 77.0\% relative to the best competing method and recovers the five training groups with the lowest reference Shapley values in 49 of 50 runs.

Section~\ref{sec:bayesian} develops the model and posterior inference. Section~\ref{sec:compute} derives the covariance recurrence, and Section~\ref{sec:design} presents the cyclic designs and sequential algorithm. Section~\ref{sec:simulation} reports the numerical studies, and Section~\ref{sec:discussion} concludes. The Supplementary Materials provide proofs, computational details, complete numerical summaries, and the Ames housing study.

\section{Bayesian Formulation for Shapley Values}
\label{sec:bayesian}
\subsection{The Shapley Value}
\label{sec:shapley}
A cooperative game $(\mathbb U,v)$ consists of $d$ players, $\mathbb U=\{1,\ldots,d\}$, and a value function $v:2^{\mathbb U}\to\mathbb R$, with $v(\emptyset)=0$. For a permutation $\pi$ of the players, let $P_\pi^i$ denote the set of players preceding $i$. The Shapley value averages player $i$'s marginal contribution over the set $\Pi$ of all $d!$ permutations:
\begin{equation}\label{eq:shapleyvalue1}
\Phi_i=\frac{1}{d!}\sum_{\pi\in\Pi}\left\{v(P_{\pi}^i\cup\{i\})-v(P_{\pi}^i)\right\}.
\end{equation}
The averaging rule in Equation~\eqref{eq:shapleyvalue1} also has an axiomatic justification. We write $\Phi_i(v)$ for player $i$'s allocation when distinguishing between value functions. \citet{S1953} showed that the Shapley value is the unique allocation rule satisfying four natural requirements on how the value of a game should be distributed among its players.

\begin{samepage}
\begin{lemma}[Shapley's Uniqueness Theorem]
\label{lem:shapley_axioms}
On the class of cooperative games with player set $\mathbb U$ and $v(\emptyset)=0$, the Shapley value is the unique allocation rule satisfying the following four axioms.
\begin{enumerate}
\item \textbf{Efficiency.} The total value is fully allocated: $\sum_{i=1}^{d}\Phi_i(v)=v(\mathbb U)$.
\item \textbf{Symmetry.} If $v(S\cup\{i\})=v(S\cup\{j\})$ for every $S\subseteq\mathbb U\setminus\{i,j\}$, then $\Phi_i(v)=\Phi_j(v)$.
\item \textbf{Dummy player.} If $v(S\cup\{i\})=v(S)$ for every $S\subseteq\mathbb U\setminus\{i\}$, then $\Phi_i(v)=0$.
\item \textbf{Additivity.} For any two value functions $v$ and $w$, $\Phi_i(v+w)=\Phi_i(v)+\Phi_i(w)$ for each player $i$.
\end{enumerate}
\end{lemma}
\end{samepage}

Grouping permutations by the set of players preceding $i$ gives the equivalent coalition representation
\begin{equation}\label{eq:shapleyvalue2}
\Phi_i=\frac{1}{d}\sum_{T\subseteq\mathbb U\setminus\{i\}}
\binom{d-1}{|T|}^{-1}\left\{v(T\cup\{i\})-v(T)\right\}.
\end{equation}
Thus each contribution is a known linear combination of coalition values. Let $\bm V=(v(S))_{S\subseteq\mathbb U}$ be the column vector of all $2^d$ values, ordered first by coalition size and then lexicographically (shortlex order). The coefficient of $v(S)$ in player $i$'s Shapley value is $l_i(S)=d^{-1}\binom{d-1}{|S|-1}^{-1}$ if $i\in S$ and $l_i(S)=-d^{-1}\binom{d-1}{|S|}^{-1}$ otherwise.
Write $\bm l_i=(l_i(S))_{S\subseteq\mathbb U}$ for the coefficient vector and collect these vectors as the rows of $\bm L\in\mathbb R^{d\times2^d}$. With $\bm\Phi=(\Phi_1,\ldots,\Phi_d)'$, we have
\begin{equation}\label{eq:shapleyvalue4}
\bm\Phi=\bm L\bm V.
\end{equation}
A model for coalition values therefore gives a joint distribution for all player contributions.

\subsection{A Gaussian-Process Model for Coalition Values}
\label{subsec:beyesianmodel}

With only a subset of coalitions evaluated, inference requires relating their observed values to those of unevaluated coalitions. Represent coalition $S$ by $\bm x^S\in\{-1,1\}^d$, where $x_j^S=1$ if $j\in S$ and $x_j^S=-1$ otherwise. This coding treats player inclusion as a two-level factor and the coalition value as the corresponding response. The factorial representation of coalition values in \citet{ZMHZ2026} motivates an affine mean for additive contributions and a residual process that allows interactions. Following Bayesian approaches to two-level factorial prediction \citep{MMY1995}, we use a Gaussian process to describe uncertainty about the unevaluated values of $v(S)$:
\begin{equation}
\label{eq:additive_gp_model}
V(S)=\bm f(S)'\bm\beta+Z(S),
\qquad
\bm f(S)=(1,(\bm x^S)')',
\qquad
Z\sim\operatorname{GP}(0,\sigma^2R_\gamma),
\end{equation}
where $\bm\beta=(\beta_0,\ldots,\beta_d)'$. The affine mean captures additive contributions, while the residual process allows departures from this mean, including interactions among players. Adding player $j$ to a coalition not containing $j$ changes the affine mean by $2\beta_j$. The affine mean therefore contributes $2\beta_j$ to player $j$'s Shapley value, while the intercept contributes zero.

The covariance relates coalitions through their membership patterns. We use a correlation that depends only on the distance between their coded vectors,
\begin{equation}
\label{eq:kernelgeneral}
R(S,T)=R_\gamma^*(\|\bm x^S-\bm x^T\|_1),
\end{equation}
with $R_\gamma^*(0)=1$. This distance is twice the number of players whose membership differs between $S$ and $T$. We adopt the Euclidean Mat\'{e}rn-3/2 correlation, which in this notation is
\begin{equation}
\label{eq:matern_euclidean_stageone}
R_\gamma^*(t)=\bigl(1+\sqrt{3}\gamma\sqrt{2t}\bigr)
\exp\bigl(-\sqrt{3}\gamma\sqrt{2t}\bigr),\qquad\gamma>0.
\end{equation}
Here $\sqrt{2t}$ is the Euclidean distance on the coded cube, and $\gamma$ controls how quickly correlation decreases with distance.

Let $\bm F$ collect the rows $\bm f(S)'$ over all coalitions and let $\bm R=(R(S,T))_{S,T\subseteq\mathbb U}$. The model gives $\bm V\mid\bm\beta,\gamma,\sigma^2\sim\mathcal N(\bm F\bm\beta,\sigma^2\bm R)$, so the Shapley vector $\bm\Phi=\bm L\bm V$ is also Gaussian. Suppose $n$ distinct coalitions $S_1,\ldots,S_n$ have been evaluated. Write $D=(\bm x^{S_1},\ldots,\bm x^{S_n})'$, denote their observed values by $\bm V_D$, and set $\bm F_D=[\bm1_n,D]$. We treat evaluated values as known and condition on $V(S_i)=v(S_i)$, including the known empty-coalition value $V(\emptyset)=0$.

Let $\bm R_D$ be the correlation matrix of the observed coalitions and $\bm R_{:,D}$ their cross-correlation with all coalitions. For every $\gamma>0$, the Mat\'{e}rn correlation in Equation~\eqref{eq:matern_euclidean_stageone} has a strictly positive spectral density \citep[Section~4.2]{RW2006}. Hence $\bm R$ is positive definite on the full cube, as is its principal submatrix $\bm R_D$ for any set of distinct coalitions. We further require
\begin{equation}
\label{eq:kriging_rank_conditions}
\operatorname{rank}(\bm F_D)=d+1,
\end{equation}
so that the trend can be estimated from the observed design. With $\bm W_D=\bm L\bm R_{:,D}$, the joint distribution is
\begin{equation}
\label{eq:joint_phi_vd}
\begin{pmatrix}\bm\Phi\\\bm V_D\end{pmatrix}
\Bigm|\bm\beta,\gamma,\sigma^2
\sim\mathcal N\left(
\begin{pmatrix}\bm L\bm F\\\bm F_D\end{pmatrix}\bm\beta,\;
\sigma^2\begin{pmatrix}
\bm L\bm R\bm L'&\bm W_D\\
\bm W_D'&\bm R_D
\end{pmatrix}\right).
\end{equation}
The cross-covariance $\sigma^2\bm W_D$ determines how the observed coalition values inform player contributions.

We assign the flat prior $\pi(\bm\beta)\propto1$ and initially hold $\gamma$ and $\sigma^2$ fixed. Conditioning on $\bm V_D$ and integrating out $\bm\beta$ gives a Gaussian posterior with universal-kriging moments \citep{SWN2003},
\begin{equation}
\label{eq:postmean}
E(\bm\Phi\mid\bm V_D,\gamma,\sigma^2)
=\bm L\bm F\hat{\bm\beta}+\bm W_D\bm R_D^{-1}(\bm V_D-\bm F_D\hat{\bm\beta}),
\end{equation}
\begin{equation}
\label{eq:postcov}
\operatorname{Cov}(\bm\Phi\mid\bm V_D,\gamma,\sigma^2)
=\sigma^2\left\{\bm L\bm R\bm L'
-\bm W_D\bm R_D^{-1}\bm W_D'
+\bm Q(\bm F_D'\bm R_D^{-1}\bm F_D)^{-1}\bm Q'\right\},
\end{equation}
where
\[
\hat{\bm\beta}=(\bm F_D'\bm R_D^{-1}\bm F_D)^{-1}
\bm F_D'\bm R_D^{-1}\bm V_D,
\qquad
\bm Q=\bm L\bm F-\bm W_D\bm R_D^{-1}\bm F_D.
\]
The posterior mean combines the fitted additive contributions with a correction learned from the observed residuals. For an additive game, these residuals vanish and the posterior mean recovers the exact Shapley vector. The posterior covariance measures the remaining uncertainty given the evaluated coalition values; its final term accounts for estimating the trend. Section~\ref{subsec:hyperparameter} describes estimation of $\gamma$ and $\sigma^2$, whose fitted values are used in the resulting empirical-Bayes posterior.

The required covariance terms, $\bm L\bm R\bm L'$ and $\bm W_D$, have dimensions $d\times d$ and $d\times n$, respectively. Direct evaluation of $\bm W_D$ sums over all $2^d$ coalitions, and $\bm L\bm R\bm L'$ requires sums over pairs of coalitions. Section~\ref{sec:compute} uses the structure of the correlation to evaluate these terms through polynomial-time calculations.

\subsection{Axiomatic Properties of the Bayesian Estimator}
\label{subsec:axioms}

Lemma~\ref{lem:shapley_axioms} characterizes the Shapley value through its four axioms. Efficiency preserves the total game value, and additivity allows allocations from separate games to be combined. Symmetry treats players with identical marginal contributions equally, while the dummy player axiom assigns zero to players who never change a coalition's value. Under partial observation, distinct games can agree on all evaluated coalitions but have different Shapley vectors, so an estimator based on these observations cannot satisfy all four axioms for every game. We give conditions under which the posterior mean satisfies efficiency, additivity, and pair symmetry. We also explain why the Gaussian process may produce nonzero estimates for dummy players.

Throughout this subsection, we use the model in Section~\ref{subsec:beyesianmodel} and the rank condition in Equation~\eqref{eq:kriging_rank_conditions}. Write $\hat{\bm\Phi}_{D,\gamma}(\bm y)$ for the posterior mean in Equation~\eqref{eq:postmean} with observation vector $\bm y$.

\begin{theorem}[Efficiency with observed endpoints]
\label{thm:efficiency}
Suppose that $D$ includes both $\emptyset$ and $\mathbb U$. For each admissible $\gamma$,
\[
\sum_{i=1}^{d}\hat\Phi_{D,\gamma,i}(\bm V_D)
=v(\mathbb U)-v(\emptyset).
\]
\end{theorem}

The posterior mean therefore allocates the observed total value exactly, even though only a subset of coalitions has been evaluated.

\begin{theorem}[Additivity at fixed design and correlation parameter]
\label{thm:additivity}
Fix a design $D$ and a common admissible value of $\gamma$. For any observation vectors $\bm y_1,\bm y_2\in\mathbb R^n$ and constants $a_1,a_2\in\mathbb R$,
\[
\hat{\bm\Phi}_{D,\gamma}(a_1\bm y_1+a_2\bm y_2)
=a_1\hat{\bm\Phi}_{D,\gamma}(\bm y_1)
+a_2\hat{\bm\Phi}_{D,\gamma}(\bm y_2).
\]
\end{theorem}

Under a common design and correlation model, linear combinations of value functions give the same linear combinations of their estimated allocations. The next result relates equal treatment of symmetric players to symmetry of the observed design.

\begin{theorem}[Pair symmetry]
\label{thm:symmetry}
Suppose that players $i$ and $j$ are symmetric in the game, meaning that $v(S\cup\{i\})=v(S\cup\{j\})$ for every $S\subseteq\mathbb U\setminus\{i,j\}$. Let $\bm P$ be the $d\times d$ permutation matrix that exchanges these two players. If there is an $n\times n$ row permutation matrix $\bm J$ such that
\[
D\bm P=\bm JD,
\]
then, for any fixed admissible $\gamma$,
\[
\hat\Phi_{D,\gamma,i}(\bm V_D)
=\hat\Phi_{D,\gamma,j}(\bm V_D).
\]
\end{theorem}

The design condition means that exchanging the two players only reorders the evaluated coalitions. Their equal roles in the game are then reflected in equal posterior estimates. Requiring this invariance for every pair gives the following characterization.

\begin{corollary}[Permutation-invariant designs]
\label{cor:universal_symmetry}
For a design with distinct rows, the following conditions are equivalent: (i) its row set is invariant under every permutation of the players; (ii) it is a union of complete coalition-size layers. Equivalently, whenever the design contains a coalition of size $k$, it contains all $\binom{d}{k}$ coalitions of that size. Under the model and rank conditions above, such a design satisfies the condition in Theorem~\ref{thm:symmetry} for every pair of players.
\end{corollary}

Corollary~\ref{cor:universal_symmetry} shows that enforcing symmetry through full permutation invariance requires complete coalition-size layers. At intermediate coalition sizes, these layers can be prohibitively large. We therefore relax strict preservation of the symmetry axiom and use the smaller cyclic designs developed in Section~\ref{sec:design}. These designs give all players equal posterior marginal variances, providing fairness in posterior precision within a feasible evaluation budget.

The dummy player axiom involves a different compromise. A dummy player has zero marginal contribution to every coalition and hence a zero Shapley value. Under partial observation, kriging borrows information across coalitions through the correlation matrix $\bm R$ to predict unevaluated values. This smoothing can produce nonzero predicted marginal contributions for a dummy player. Explicitly modeling main effects through the affine mean can reduce this deviation, but does not force the resulting Shapley estimate to be exactly zero.

In our numerical studies, symmetric players receive similar estimates and dummy players receive estimates near zero. Supplementary Section~\ref{supp-subsec:empirical_axioms} reports the discrepancies for all four games.

\subsection{Hyperparameter Estimation}
\label{subsec:hyperparameter}

The posterior depends on the correlation parameter $\gamma$ and the process scale $\sigma^2$. We estimate $\gamma$ by restricted maximum likelihood (REML) \citep{PT1971,SWN2003} and use leave-one-out cross-validation (LOOCV) to estimate the final scale.

Let $p=d+1$ and assume $n>p$. At a given correlation parameter $\gamma$, removing the affine trend gives the residual precision matrix
\begin{equation}
\label{eq:residual_precision}
\bm P_\gamma=\bm R_D(\gamma)^{-1}
-\bm R_D(\gamma)^{-1}\bm F_D
\bigl(\bm F_D'\bm R_D(\gamma)^{-1}\bm F_D\bigr)^{-1}
\bm F_D'\bm R_D(\gamma)^{-1}.
\end{equation}
The REML scale estimate at a given $\gamma$ is
\begin{equation}
\label{eq:sigmahat}
\hat\sigma_{\mathrm{REML}}^2(\gamma)
=\frac{\bm V_D'\bm P_\gamma\bm V_D}{n-p}.
\end{equation}
For nonzero residuals, we minimize the profiled REML criterion over the specified range of $\gamma$:
\begin{equation}
\label{gammahat}
\hat\gamma\in\operatorname*{argmin}_\gamma
\left\{(n-p)\log\hat\sigma_{\mathrm{REML}}^2(\gamma)
+\log|\bm R_D(\gamma)|
+\log|\bm F_D'\bm R_D(\gamma)^{-1}\bm F_D|\right\}.
\end{equation}

The final scale is obtained by averaging squared leave-one-out errors relative to their predictive variances \citep{B2013}. With $\hat\gamma$ fixed and the trend refitted after each deletion, let $\hat v_{-i}(S_i)$ and $s_{-i}^2(S_i)$ denote the predictor and its variance at unit process scale. Set $\bm P=\bm P_{\hat\gamma}$ and assume the trend matrix retains full column rank after each deletion, equivalently $P_{ii}>0$. The leave-one-out identities give
\begin{equation}
\label{eq:sigmahat_loocv}
\hat\sigma^2=\hat\sigma_{\mathrm{LOOCV}}^2(\hat\gamma)
=\frac{1}{n}\sum_{i=1}^{n}
\frac{\{v(S_i)-\hat v_{-i}(S_i)\}^2}{s_{-i}^2(S_i)}
=\frac{1}{n}\sum_{i=1}^{n}\frac{(\bm P\bm V_D)_i^2}{P_{ii}}.
\end{equation}
Supplementary Section~\ref{supp-sec:supp_loo} provides the posterior-moment, residual-contrast, and leave-one-out derivations.

\subsection{Statistical Inference for Shapley Values}
\label{subsec:inference}

Using the fitted covariance parameters, write $\bm\mu_D$ and $\bm C_D$ for the posterior mean and covariance. For player $i$ with $C_{D,ii}>0$, a central $(1-\alpha)$ conditional credible interval is
\[
\left[\mu_{D,i}-z_{1-\alpha/2}\sqrt{C_{D,ii}},\;
\mu_{D,i}+z_{1-\alpha/2}\sqrt{C_{D,ii}}\right],
\]
where $z_{1-\alpha/2}$ is the $(1-\alpha/2)$ quantile of the standard normal distribution.

The joint posterior also allows us to compare players and quantify uncertainty in their rankings (Supplementary Section~\ref{supp-sec:supp_loo}). The marginal variances guide the choice of coalitions to evaluate next. Both tasks require an efficient way to compute the posterior moments.

\section{Analytical Simplifications for Posterior Computation}
\label{sec:compute}
The posterior moments involve three products over the full coalition space: the main-effect projection $\bm L\bm F$, the normalized cross-covariance $\bm W_D=\bm L\bm R_{:,D}$, and the normalized prior covariance $\bm L\bm R\bm L'$. The resulting matrices have dimensions $d\times(d+1)$, $d\times n$, and $d\times d$, respectively. Direct multiplication, however, involves matrices with $2^d$ rows or columns. For $d=20$, the correlation matrix $\bm R$ alone has more than $10^{12}$ entries, even if we observe only a few coalitions.

The main-effect projection follows from the two-level coding. For any design, a single table of $d$ numbers determines both covariance terms. We use the efficiency axiom first to construct the table one coalition size at a time and then to recover the covariances between Shapley values. Supplementary Section~\ref{supp-subsec:supp_covariance_proofs} gives the proofs.

\subsection{Main-Effect Projection}
The affine trend can be simplified directly. Its intercept is constant across coalitions and therefore cancels when computing a player's marginal contribution. Adding player $i$ changes only the coded indicator for $i$, from $-1$ to $1$. Applying the Shapley operator to these basis functions gives the following result.
\begin{proposition}
\label{pro:LF}
The main-effect projection is
\begin{equation}\label{eq:main_effect_projection}
\bm L\bm F=(\bm 0_d,2\bm I_d).
\end{equation}
\end{proposition}
This identity is consistent with the factorial-effect representation of Shapley values in \citet{ZMHZ2026}. It reduces the conditional prior mean to $2(\beta_1,\ldots,\beta_d)'$ and gives the fitted trend contribution in Equation~\eqref{eq:postmean} directly as $2(\hat\beta_1,\ldots,\hat\beta_d)'$. Conventional multiplication of $\bm L$ and $\bm F$ costs $O(d^2 2^d)$ operations; the identity eliminates that multiplication, and obtaining the trend contribution requires only $O(d)$ operations.

\subsection{Normalized Cross-Covariance}
\label{subsec:cross_collapse}
Consider the covariance between a player's Shapley value and the value of a coalition $S$. For the prior calculations in this subsection and the next, we fix $\bm\beta$ and $\gamma$ and set $\sigma^2=1$. Then $W_{iS}=\operatorname{Cov}\{\Phi_i,V(S)\}$ is an entry of $\bm W=\bm L\bm R$. The columns for the observed coalitions form $\bm W_D$.

Computing even one entry directly involves all $2^d$ coalitions, yet the sum of a whole column requires just two correlations. Along every ordering, the marginal contributions telescope, giving the efficiency identity $\sum_{i=1}^d\Phi_i=V(\mathbb U)-V(\emptyset)$. Taking covariances with $V(S)$ yields, for $|S|=s$,
\[
 \sum_{i=1}^d W_{iS}
 =\operatorname{Cov}\{V(\mathbb U)-V(\emptyset),V(S)\}
 =r_{d-s}-r_s,
\]
where $r_s=R_\gamma^*(2s)$ is the correlation between coalitions that differ by $s$ players.

Relabeling the players preserves all coalition distances. Thus $W_{iS}$ depends only on the size of $S$ and whether $i$ belongs to $S$. For the empty coalition, all $d$ entries equal $(r_d-r_0)/d$. For $0<s<d$, the column sum gives one equation for two unknowns: the common entry for members and the common entry for nonmembers.

To obtain a second relation, consider a player $i\notin S$. Taking covariances with $V(S)$ in Equation~\eqref{eq:shapleyvalue2} expresses $W_{iS}$ as a weighted average of the differences $R(T\cup\{i\},S)-R(T,S)$ over sets $T$ not containing $i$. Adding $i$ to $S$ interchanges the distances to $T$ and $T\cup\{i\}$, so every difference changes sign. Thus
\[
 W_{i,S\cup\{i\}}=-W_{iS}.
\]
For example, starting from the empty coalition gives $W_{i,\{i\}}=-W_{i,\emptyset}=(r_0-r_d)/d$. The column sum for $\{i\}$ then determines the common entry for the other $d-1$ players.

The same two steps take us from each coalition size to the next. Let $\Lambda(a)$ denote the entry for a member of a coalition with $a$ other players. At size $s$, each member contributes $\Lambda(s-1)$ to the column sum and each nonmember contributes $-\Lambda(s)$. Hence
\[
 s\Lambda(s-1)-(d-s)\Lambda(s)=r_{d-s}-r_s,\qquad 1\le s\le d-1.
\]
The full coalition gives $\Lambda(d-1)=(r_0-r_d)/d=\Lambda(0)$. Working backward from this end gives the same recurrence, so we need only compute the first half of the sequence.

\begin{theorem}\label{the:cross_collapse}
For every player $i$ and coalition $S$,
\[
 W_{iS}=x_i^S\Lambda(a),\qquad a=|S\setminus\{i\}|.
\]
The sequence satisfies $\Lambda(d-1-a)=\Lambda(a)$ and
\begin{equation}\label{eq:lambda_lookup}
 \Lambda(0)=\frac{r_0-r_d}{d},\qquad
 \Lambda(s)=\frac{s\Lambda(s-1)+r_s-r_{d-s}}{d-s},\quad
 1\le s\le\left\lfloor\frac{d-1}{2}\right\rfloor .
\end{equation}
\end{theorem}

For fixed $\gamma$, we compute the table once in $O(d)$ operations. For any observed or candidate coalition of known size, each entry then requires only a lookup and a choice of sign.

\subsection{Normalized Prior Covariance}
\label{subsec:prior_collapse}
We can now obtain the prior covariance $\bm L\bm R\bm L'$ without another sum over coalitions. Since relabeling the players preserves all coalition distances, the Shapley values have a common prior variance $\nu$ and every distinct pair has the same prior covariance $c$.

To find $\nu$, take the covariance of both sides of Equation~\eqref{eq:shapleyvalue1} with $\Phi_i$. If $T$ is the set of $a$ players preceding $i$, Theorem~\ref{the:cross_collapse} gives
\[
 \operatorname{Cov}\{\Phi_i,V(T\cup\{i\})-V(T)\}
 =W_{i,T\cup\{i\}}-W_{iT}=2\Lambda(a).
\]
Player $i$ is equally likely to occupy any of the $d$ positions in a random ordering. Thus $\nu$ is the average of $2\Lambda(a)$ over $a=0,\ldots,d-1$.

To find $c$, we again use efficiency, this time taking the covariance with $\Phi_i$ rather than $V(S)$. This gives the sum of row $i$ of the prior covariance matrix:
\[
 \nu+(d-1)c=\sum_{j=1}^d\operatorname{Cov}(\Phi_i,\Phi_j)
 =W_{i,\mathbb U}-W_{i,\emptyset}=2\Lambda(0).
\]

\begin{theorem}\label{the:prior_collapse}
For $d\ge2$, the normalized prior covariance is
\[
 \bm L\bm R\bm L'=(\nu-c)\bm I_d+c\bm1_d\bm1_d',
 \qquad
 \nu=\frac{2}{d}\sum_{a=0}^{d-1}\Lambda(a),\qquad
 c=\frac{2\Lambda(0)-\nu}{d-1}.
\]
\end{theorem}

For each new $\gamma$, computing the table and the two scalars $\nu$ and $c$ takes a total of $O(d)$ operations. Table~\ref{tab:complexity} distinguishes this cost from that of writing out the matrices. We take the coalition sizes as given and count each kernel evaluation as a constant-cost operation.

\begin{table}[htbp]
\centering
\caption{Arithmetic costs for the three matrix products. The last column gives the additional cost of forming a dense matrix from its compact representation.}
\label{tab:complexity}
\begingroup\normalsize\setlength{\tabcolsep}{3pt}
\begin{tabular*}{\linewidth}{@{\extracolsep{\fill}}lccc@{}}
\toprule
Product & Direct multiplication & Compact representation & Dense output\\
\midrule
$\bm L\bm F$ & $O(d^2 2^d)$ & $O(1)$ & $O(d^2)$\\
$\bm W_D$ & $O(nd2^d)$ & $O(d)$ & $O(nd)$\\
$\bm L\bm R\bm L'$ & $O(d\,2^{2d})$ & $O(d)$ & $O(d^2)$\\
\bottomrule
\end{tabular*}
\endgroup
\end{table}

These identities eliminate the sums over all $2^d$ coalitions. For a general design $D$ satisfying Equation~\eqref{eq:kriging_rank_conditions}, a dense calculation of the posterior moments at fixed covariance parameters now costs $O(n^3)$ operations, mainly to factor the $n\times n$ matrix $\bm R_D$. In sequential design, the challenge is to compare many extensions of $D$ without repeating this factorization for each candidate.

\section{Design and Active Learning for Shapley Inference}
\label{sec:design}

How much would a proposed set of coalition evaluations improve the precision of our Shapley estimates? For fixed covariance parameters, the posterior covariance in Equation~\eqref{eq:postcov} depends only on which coalitions we evaluate. We can therefore compare candidate designs before observing any new values. As observations accumulate, we periodically reestimate $\gamma$ to guide subsequent choices.

Following the Bayesian design approach for factorial experiments \citep{K2001,J2006}, we use the A-criterion to minimize the average posterior variance across players,
\[
\frac{1}{d}\operatorname{tr}\{\operatorname{Cov}(\bm{\Phi}\mid\bm{V}_D,\gamma,\sigma^2)\}.
\]
A small average variance can conceal substantial uncertainty about individual players. We want to balance precision across players while keeping the cost of comparing candidate designs low.

We address both concerns by evaluating coalitions in cyclic batches. Section~\ref{subsec:cyclic_design} shows how these batches balance posterior variances and relates the A-criterion to the worst-case error across players. Section~\ref{subsec:dft_accel} uses the cyclic structure to compare batches efficiently, and Section~\ref{subsec:active_learning} gives the resulting algorithm.

\subsection{Cyclic Designs and Batch Selection}
\label{subsec:cyclic_design}

Arrange the $d$ players in a circle. A shift replaces each member of a coalition by the next player in the circle. The permutation defining this shift is a full cycle: repeated shifts move each player through all $d$ positions.

\begin{definition}[Full Cycles]\label{def:fc}
A full cycle in $\operatorname{Sym}(d)$ is a permutation $\tau=(a_1\,a_2\,\cdots\,a_d)$, where $(a_1,\ldots,a_d)$ is a permutation of $\{1,\ldots,d\}$, with $\tau(a_i)=a_{i+1}$ for $i<d$ and $\tau(a_d)=a_1$.
\end{definition}

Write $\bm P_\pi$ for the permutation matrix associated with $\pi$. Right multiplication of $D$ by $\bm P_\tau$ relabels the players, whereas left multiplication by a permutation matrix reorders the coalitions.

\begin{definition}[Cyclic Designs]\label{def:pd}
A design $D\in\{-1,1\}^{n\times d}$ with no duplicate rows is cyclic if there exist a full cycle $\tau\in\operatorname{Sym}(d)$ and a row permutation $\rho\in\operatorname{Sym}(n)$ such that
\[
D\bm{P}_{\tau}=\bm{P}_{\rho}D.
\]
\end{definition}

Thus, for a cyclic design, the set of observed coalitions is invariant under $\tau$. Relabeling the players permutes their posterior variances, whereas reordering the coalitions leaves these variances unchanged. Since successive shifts can take any player to any other, the variances must all be equal.

\begin{theorem}
\label{thm:equal_variance}
Under the model in Section~\ref{subsec:beyesianmodel}, let $D$ be cyclic and let $\bm{F}_D$ have rank $d+1$. For fixed $\gamma$ and $\sigma^2>0$, the posterior covariance in Equation~\eqref{eq:postcov} has identical diagonal entries:
\[
\operatorname{Var}(\Phi_1\mid\bm{V}_D,\gamma,\sigma^2)
=\cdots=
\operatorname{Var}(\Phi_d\mid\bm{V}_D,\gamma,\sigma^2).
\]
\end{theorem}

For a cyclic design, the average posterior variance is also the largest. When we add a batch under the same cycle, any reduction in the average applies equally to every player.

\begin{example}
\label{exp1}
For $d=4$, the empty coalition, the four singletons and the full coalition form a cyclic design under $\tau=(1\,2\,3\,4)$. Since $\bm F_D=[\bm1_6,D]$ has rank $5$, Theorem~\ref{thm:equal_variance} applies. With the Mat\'{e}rn correlation in Equation~\eqref{eq:matern_euclidean_stageone}, $\gamma=0.1$ and $\sigma^2=1$, the common posterior variance is approximately $8.30\times10^{-3}$.
\end{example}

Suppose we can afford four more evaluations. Both the four adjacent pairs and the four triples preserve balance across players. How can we construct such batches for larger games?

The two alternatives suggest a simple way to organize the search. Shifting $\{1,2\}$ around the circle gives the four adjacent pairs, while shifting $\{1,2,3\}$ gives the four triples. In either case, one coalition specifies the entire batch. For general $d$, we use the same cycle to generate one batch from each row of a matrix $B$. We include both endpoint coalitions to ensure efficiency (Theorem~\ref{thm:efficiency}).

\begin{proposition}
\label{pro:bd}
Let $B\in\{-1,1\}^{m\times d}$ and let $\tau$ be a full cycle. If
\[
D=\bigl(-\bm1_d,\ B',\ (B\bm P_\tau)',\ldots,
(B\bm P_\tau^{d-1})',\ \bm1_d\bigr)'
\]
contains no duplicate rows, then it is a cyclic design with $n=2+dm$.
\end{proposition}

We call $B$ a \emph{base design} of $D$. In Example~\ref{exp1}, the initial design has just one base row, $(1,-1,-1,-1)$. Adding a batch amounts to appending one row to $B$.

Before restricting our search to base designs, we need to know whether this construction covers all cyclic designs with both endpoints. The number of distinct shifts of any row divides $d$. When $d$ is prime, only the two endpoints have fewer than $d$ distinct shifts. All other rows therefore fall into batches of size $d$.

\begin{theorem}
\label{the:bd}
Let $d$ be prime, and let $D$ be a cyclic design containing $-\bm{1}_d^{\prime}$ and $\bm{1}_d^{\prime}$. For any full cycle $\tau$ under which $D$ is invariant, there exist a row permutation $\rho^*$ and a base design $B$ with $m=(n-2)/d$ rows such that
\[
\bm P_{\rho^*}D
=\bigl(-\bm1_d,\ B',\ (B\bm P_\tau)',\ldots,
(B\bm P_\tau^{d-1})',\ \bm1_d\bigr)'.
\]
\end{theorem}

Theorem~\ref{the:bd} reduces the search to a base design and a cycle. At first sight, we still have $(d-1)!$ full cycles to consider. Changing the cycle, however, simply rearranges the players around the circle. If we permute the columns of $B$ accordingly, the common posterior variance stays the same.

\begin{theorem}
\label{the:tau}
Let $\tau_1$ and $\tau_2$ be full cycles on $d\ge2$ players. Suppose $B_1$ and $\tau_1$ generate a design $D_1$ as in Proposition~\ref{pro:bd} satisfying the conditions of Theorem~\ref{thm:equal_variance}. Then there exists a base design $B_2$ such that $B_2$ and $\tau_2$ generate a design $D_2$ with the same common posterior variance as $D_1$ at fixed $(\gamma,\sigma^2)$.
\end{theorem}

We can thus fix $\tau=(1\,2\,\cdots\,d)$ at the outset and search only over $B$. For prime $d$, this preserves all attainable common variances among cyclic designs with both endpoints.

\begin{remark}
For composite $d$, some coalitions have fewer than $d$ distinct shifts. In Example~\ref{exp1}, the shifts of $\{1,3\}$ give only $\{1,3\}$ and $\{2,4\}$. One can add dummy players to reach a prime number without changing the original players' Shapley values. In Section~\ref{sec:simulation}, we retain the original $d$ players and obtain good results using only batches of size $d$.
\end{remark}

In Example~\ref{exp1}, $\{1,2\}$ and $\{2,3\}$ generate the same four adjacent pairs. To compare each batch only once, we group all cyclic shifts of a row into an \emph{orbit}.

\begin{proposition}
\label{prop:orbit_purify}
Let $\mathcal B=\{-1,1\}^d$ and let $\mathcal G=\langle\tau\rangle$ act on $\mathcal B$ by cyclic coordinate shifts. The orbit of $b\in\mathcal B$ and the corresponding quotient set are
\[
[b]=\{b\bm P_\tau^k:k=0,\ldots,d-1\},
\qquad
\mathcal B/\mathcal G=\{[b]:b\in\mathcal B\}.
\]
All rows in an orbit generate the same batch. The design in Proposition~\ref{pro:bd} has distinct rows if and only if the $m$ rows of $B$ represent distinct nonendpoint orbits of length $d$. Thus we need only select $m$ such orbits from $\mathcal B/\mathcal G$.
\end{proposition}

Adding an unused orbit $[b]$ of length $d$ preserves cyclicity and full column rank. Let $\bm\Sigma_D(\gamma)$ denote the covariance in Equation~\eqref{eq:postcov} at $\sigma^2=1$. We choose the extension $D^+=D\cup[b]$ with the smallest average posterior variance. By Theorem~\ref{thm:equal_variance}, we need only compute the variance for one player:
\begin{equation}\label{eq:abcds_acquisition}
 \mathcal A_\gamma(D^+)
 =\frac{1}{d}\operatorname{tr}\{\bm\Sigma_{D^+}(\gamma)\}
 =\{\bm\Sigma_{D^+}(\gamma)\}_{11}.
\end{equation}

Minimizing the criterion in Equation~\eqref{eq:abcds_acquisition} gives the smallest posterior variance for every player. Does this choice also control the error in estimating the Shapley values? The next result answers this question in terms of the worst-case error across players.

We now regard the game as fixed but unknown. Two games can agree on every observed coalition yet have arbitrarily different Shapley values. To obtain a finite error bound, we must therefore restrict the class of games. Since the posterior mean recovers additive games exactly, we limit only departures from additivity. For $r\ge0$, define
\[
 \mathcal V_\gamma(r)=
 \left\{\bm v:v(\emptyset)=0,\ 
 \min_{\bm\beta}(\bm v-\bm F\bm\beta)'\bm R^{-1}
    (\bm v-\bm F\bm\beta)\le r^2\right\}.
\]
These games lie within distance $r$ of an additive game in the $\bm R^{-1}$-norm. For each batch, we seek the estimator that minimizes the largest absolute error over all players and all games in $\mathcal V_\gamma(r)$ consistent with the current observations $\bm v_D=\bm y$.

\begin{corollary}\label{cor:batch_selection}
Let $D$ satisfy the conditions of Theorem~\ref{thm:equal_variance} and contain both endpoints. Fix $\gamma$ and suppose $\bm y$ is consistent with a game in $\mathcal V_\gamma(r)$. For each candidate orbit under this cycle,
\[
 \inf_T\ \sup_{\substack{\bm v\in\mathcal V_\gamma(r)\\ \bm v_D=\bm y}}
 \big\|T(\bm v_{D^+})-\bm L\bm v\big\|_\infty
 =\delta_D\sqrt{\mathcal A_\gamma(D^+)},\qquad
 \delta_D=\sqrt{r^2-\bm y'\bm P_\gamma\bm y},
\]
where $\bm P_\gamma$ is given in Equation~\eqref{eq:residual_precision} and $T$ ranges over all estimators based on the expanded observations. The posterior mean at the same $\gamma$ attains the infimum.
\end{corollary}

The quantity $\bm y'\bm P_\gamma\bm y$ is the smallest squared distance to additivity consistent with the observations. Thus $\delta_D$ is the same for all candidates. The worst-case error is therefore proportional to the largest posterior standard deviation at unit scale (Supplementary Section~\ref{supp-subsec:supp_design_proofs}). Since all players have the same posterior variance, minimizing the average in Equation~\eqref{eq:abcds_acquisition} also minimizes the worst-case error at the next step.

\subsection{Spectral Updates for Batch Selection}
\label{subsec:dft_accel}

The designs in Equation~\eqref{eq:abcds_acquisition} differ only in the proposed batch. We can therefore compare the batches by how much each would reduce the common posterior variance. The same cyclic shifts that balance precision across players allow us to compute these reductions without factoring a new covariance matrix for each candidate.

Suppose we have evaluated both endpoints and $t$ full orbits. Arrange the $td$ nonendpoint observations in a $t\times d$ array, with one row per orbit and one column per shift. A new batch adds one row. Let $S_{a,u}$ denote the coalition in row $a$ and column $u$, obtained by shifting base row $a$ to the right by $u$ positions. We number the players in cycle order from $0$ to $d-1$ and take player and shift indices modulo $d$.

Shifting two coalitions together preserves their distance. By Theorem~\ref{the:cross_collapse}, shifting a player and a coalition together also preserves their cross-covariance. Thus
\[
 R(S_{a,u},S_{b,v})=R(S_{a,0},S_{b,v-u}),\qquad
 W_{j+u,S_{a,u}}=W_{j,S_{a,0}} .
\]
Only the relative shift matters in either identity. The corresponding $d\times d$ blocks of $\bm R_D$ and $\bm W_D$ are therefore circulant. The Fourier basis diagonalizes both sets of blocks, so we apply the same transform to each row of the array and to the Shapley vector.

Let $\bm y_u$ be column $u$ of the array and $\bm U$ the unitary discrete Fourier transform with entries $U_{ku}=d^{-1/2}\omega^{ku}$, where $\omega=\exp(-2\pi\mathrm i/d)$. Write
\[
 \bm z_k=\frac{1}{\sqrt d}\sum_{u=0}^{d-1}\omega^{ku}\bm y_u,\qquad
 \bm\psi=\bm U\bm\Phi,\qquad 0\le k<d.
\]
At frequency $k$, $\bm z_k$ contains one coefficient from each of the $t$ orbits. The component $\psi_0$ is the sum of the Shapley values divided by $\sqrt d$, so efficiency determines it from the two endpoints. The remaining components are contrasts among players. Each can be predicted from just the $t$ coefficients at the matching frequency.

\begin{theorem}\label{thm:dft_diag}
Let $D$ be generated as in Proposition~\ref{pro:bd} with $\operatorname{rank}(\bm F_D)=d+1$. At fixed $\gamma$ and unit process variance, the posterior mean $m_k$ and variance $u_k$ of each $\psi_k$, $k\ne0$, can be computed from $\bm z_k$ alone, using a single trend coefficient. With $m_0=\{v(\mathbb U)-v(\emptyset)\}/\sqrt d$ and $u_0=0$, the posterior moments satisfy
\[
 \bm\mu_D=\bm U^*\bm m,\qquad
 \bm\Sigma_D(\gamma)=\bm U^*\operatorname{diag}(u_0,\ldots,u_{d-1})\bm U,\qquad
 \mathcal A_\gamma(D)=\frac1d\sum_{k=1}^{d-1}u_k,
\]
where $\bm m=(m_0,\ldots,m_{d-1})'$ and $^*$ denotes conjugate transpose.
\end{theorem}

The $d$ values in a candidate orbit $[b]$ form one new row. Transforming it adds just one coefficient $Z_k(b)$ to each $\bm z_k$. By Theorem~\ref{thm:dft_diag}, only this coefficient is needed to update $u_k$. For $k\ne0$ and unit process variance, let
\[
 S_k(b)=\operatorname{Var}\{Z_k(b)\mid\bm V_D,\gamma\},\qquad
 B_k(b)=\operatorname{Cov}\{\psi_k,Z_k(b)\mid\bm V_D,\gamma\},
\]
where $S_k(b)>0$ and the second argument of the covariance is conjugated. Both quantities account for uncertainty in the fitted trend. By Gaussian conditioning, the reduction in $u_k$ is $|B_k(b)|^2/S_k(b)$. Averaging these reductions gives
\begin{equation}\label{eq:batch_gain}
 \Delta_\gamma(b\mid D)
 =\mathcal A_\gamma(D)-\mathcal A_\gamma(D\cup[b])
 =\frac1d\sum_{k=1}^{d-1}\frac{|B_k(b)|^2}{S_k(b)} .
\end{equation}
For $u_k>0$, the fraction of variance removed at frequency $k$ is the squared modulus of the conditional correlation between $\psi_k$ and $Z_k(b)$. We can compute the gain before observing the new values. By Corollary~\ref{cor:batch_selection}, the batch with the largest gain also gives the smallest one-step worst-case error.

At each nonzero frequency, we form $t-1$ contrasts of the $t$ observations to eliminate the trend. We compute the Cholesky factor of their covariance once for all candidates. Each candidate adds one contrast, so a single triangular solve gives both $S_k(b)$ and $B_k(b)$. At fixed $\gamma$, we append one row to each factor for the selected batch. Supplementary Sections~\ref{supp-subsec:supp_design_proofs} and~\ref{supp-sec:supp_algebraic} give the derivations.

\subsection{The ABCDS Algorithm}
\label{subsec:active_learning}

Active Bayesian Cyclic Design for Shapley Estimation (ABCDS) allocates $n=dm+2$ evaluations to $m$ batches and both endpoints. We choose the first two batches so that, together with the endpoints, they give a full-rank trend matrix. We then use Equation~\eqref{eq:batch_gain} to select the batch that most reduces the common posterior variance. As observations accumulate, we periodically reestimate $\gamma$ by REML to guide subsequent choices (Algorithm~\ref{alg:active_learning}).

\begin{algorithm}[!htbp]
\caption{Active Bayesian Cyclic Design for Shapley Estimation (ABCDS)}
\label{alg:active_learning}
\begingroup
\normalsize
\begin{algorithmic}[1]
\Require Game $v$ with $d$ players, target $m\ge2$ orbits, initial $\gamma_0$, number of proposals $P$, subset size $s$, and fitting stages $2\in\mathcal T\subseteq\{2,\ldots,m\}$.
\Ensure Shapley posterior mean $\hat{\bm\Phi}$ and covariance $\hat{\bm C}_D$.
\State Generate $P$ base rows and retain one representative per distinct orbit of length $d$.
\State Draw a first representative that admits a full-rank two-orbit design.
\State Evaluate its orbit and both endpoints.
\State Sample up to $s$ candidates for the second orbit. If none gives full rank, check the rest.
\State Among the candidates giving full rank, select the one with the smallest score in Equation~\eqref{eq:abcds_acquisition} at $\gamma_0$ and evaluate its orbit.
\State Let $D$ contain both orbits and the endpoints.
\State Obtain $\hat\gamma$ by REML and compute the lookup table, spectral factors and posterior moments.
\For{$t=3,\ldots,m$}
  \State Sample up to $s$ unused representatives to form $\mathcal C_t$.
  \State Select $b^*$ maximizing $\Delta_{\hat\gamma}(b\mid D)$ over $\mathcal C_t$ by Equation~\eqref{eq:batch_gain}.
  \State Evaluate the $d$ coalitions in $[b^*]$ and set $D\gets D\cup[b^*]$.
  \If{$t\in\mathcal T$}
    \State Update $\hat\gamma$ by REML and recompute the table, factors and moments.
  \Else
    \State Extend the factors and update the moments for the selected orbit.
  \EndIf
\EndFor
\State Estimate $\hat\sigma^2$ by Equation~\eqref{eq:sigmahat_loocv}.
\State \Return $\hat{\bm\Phi}=\bm U^*\bm m$ and $\hat{\bm C}_D=\hat\sigma^2\bm U^*\operatorname{diag}(u_0,\ldots,u_{d-1})\bm U$.
\end{algorithmic}
\endgroup
\end{algorithm}

How much does active learning add to the cost of fitting the model? Suppose first that the $m$ batches are fixed in advance. Writing out the design takes $O(nd)$ operations, with $nd<n^2$. A standard Gaussian process fit would then require $O(n^3)$ operations just to factor the covariance matrix. For a cyclic design, each batch contributes only one coefficient to each of $d$ frequency blocks. Factoring these blocks once costs $O(dm^3)=O(n^3/d^2)$ operations.

To choose the next batch, ABCDS uses the same Cholesky factors for all candidates. After $t$ batches, the triangular solves cost $O(dt^2)$ per candidate, as does extending the factors for the selected batch. For bounded $s$, these costs sum to $O(d\sum_{t=1}^m t^2)=O(dm^3)$. The cost of recomputing the factors during fitting is also $O(dm^3)$ when the total number of REML evaluations is bounded.

With $P=O(m)$ proposals, ABCDS selects the batches, fits the model and computes the joint posterior of all $d$ Shapley values in $O(nd+n^3/d^2)$ operations, excluding coalition evaluations (Supplementary Section~\ref{supp-sec:supp_algorithm_cost}). Choosing the batches adaptively therefore leaves the computational order unchanged. As $d$ grows, the entire procedure requires asymptotically fewer operations than a single factorization of the dense covariance matrix.

\section{Numerical Experiments}\label{sec:simulation}

We first compare point and interval estimates in four cooperative games for which we can compute the Shapley values exactly. We also measure the cost of selecting coalitions and computing the posterior. In two applications, we use the estimates to identify influential features in breast cancer classification (WDBC) and to prioritize training images for label review (MNIST). A third application explains a house price prediction on the Ames dataset (Supplementary Section~\ref{supp-sec:ames_stagefive}).

We compare ABCDS with simple random sampling (SRS, \citealt{CGT2009}), Latin-square-based approximation (LS, \citealt{YZFLZ2024}), KernelSHAP \citep{LL2017}, unbiased KernelSHAP (Unbiased-KS, \citealt{CL2021}), truncated Monte Carlo Shapley (TMCS, \citealt{GZ2019}), and ShaplEIG \citep{RFM2026}. Each method uses $B_{\mathrm{eval}}=d(d-1)+2$ coalition evaluations per run, the minimum required by LS. We include ShaplEIG only in the simulations because of its high computational cost at the larger budgets used in the applications.

Each comparison uses 50 runs per method. We hold the games and the WDBC and Ames datasets fixed across runs. For MNIST, we use ten random groupings of the training images, with five runs per grouping. We assess accuracy in the applications against high-precision reference estimates. For WDBC and Ames, we use SRS with $d^3$ random permutations, requiring $O(d^4)$ coalition evaluations. For MNIST, we stratify by coalition size to obtain a reference vector for each grouping (Supplementary Section~\ref{supp-sec:supp_applications_stagefive}).

\subsection{Simulation Study: Accuracy, Uncertainty, and Cost}\label{subsec:simulation}
The four games differ in how a player's contribution depends on the other members of the coalition. Their value functions are
\begin{align*}
\text{SquareRoot:}\quad &v(S)=\sqrt{\sum_{i\in S}w_i},
&\text{Voting:}\quad &v(S)=\mathbf{1}_{\{\sum_{i\in S}w_i\geq q\}},\\
\text{Airport:}\quad &v(S)=\max_{i\in S}w_i,
&\text{Glove:}\quad &v(S)=\min\{|S\cap L|,|S\cap R|\},
\end{align*}
with $v(\varnothing)=0$ throughout. Here $q=\lfloor\sum_iw_i/2\rfloor$, and $L$ and $R$ index players supplying left and right gloves, respectively. In SquareRoot, a player's marginal contribution declines smoothly as the coalition gains weight. In Voting, a player contributes only by turning a losing coalition into a winning one. Airport illustrates substitution: only a requirement above the current maximum adds value. Glove illustrates complementarity: an extra glove adds value only if it completes a pair.

Each game has $d=20$ players and a budget of 382 evaluations. To examine symmetry and the dummy-player axiom, we designate three symmetric pairs and three dummy players in each game. In the three weighted games, players 1--6 have weights $(10,10,50,50,90,90)$ and players 7--9 have zero weights. We draw the remaining weights once from $\{1,\ldots,100\}$ and use them in all three games. Glove has the same pairs and dummy players, with each remaining player supplying a left or right glove. Supplementary Sections~\ref{supp-subsec:supp_fixed_games} and~\ref{supp-subsec:supp_shapleig} give the game settings, exact Shapley calculations, and ShaplEIG implementation details.

For each run, we measure accuracy by the mean absolute error, $\operatorname{MAE}=d^{-1}\sum_{i=1}^d|\widehat{\Phi}_i-\Phi_i|$. Table~\ref{tab:sim_mae_stagefour} reports its mean and standard deviation over 50 runs. ABCDS has the lowest mean MAE in SquareRoot, Voting, and Glove, improving on the best competing method in each game by 43.9\%, 22.8\%, and 15.9\%, respectively. In Airport, ABCDS ranks second to ShaplEIG.

\begin{figure}[!htbp]
\centering
\includegraphics[width=.98\linewidth]{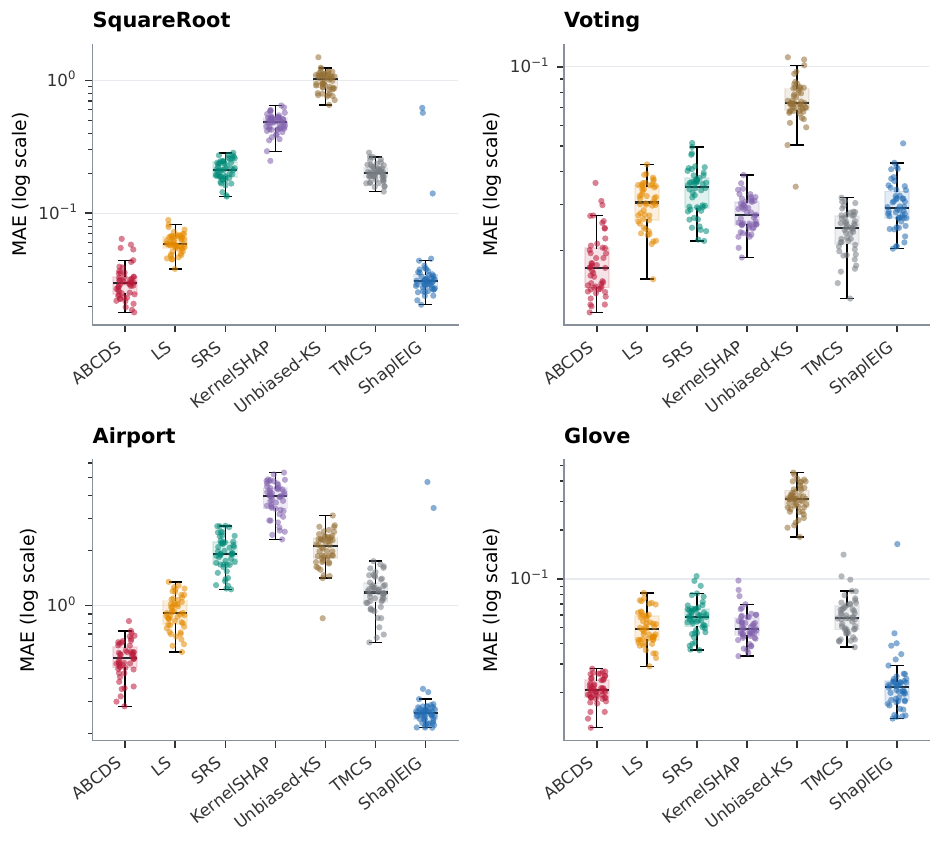}

\caption{MAE over 50 repetitions for ABCDS and the six competing methods. Each dot represents one repetition. Boxes show medians and interquartile ranges on a logarithmic scale.}
\label{fig:mae_distribution_stagefour}
\alttext{ABCDS has the lowest median MAE in SquareRoot, Voting, and Glove, while ShaplEIG has the lowest in Airport. ShaplEIG shows unusually large errors in a few runs of SquareRoot, Airport, and Glove.}
\end{figure}

ABCDS also has the smallest standard deviation of MAE in SquareRoot, Airport, and Glove. In SquareRoot, ABCDS and ShaplEIG have similar median errors (0.0298 and 0.0307), but two large errors raise the mean for ShaplEIG (Figure~\ref{fig:mae_distribution_stagefour}).

To assess the benefit of selecting batches by posterior variance, we repeated each run with the same 42 initial observations but chose the remaining batches at random. In SquareRoot, Airport, and Glove, ABCDS reduced mean MAE by 70.5\%, 63.5\%, and 32.1\%, respectively, and had a lower MAE in at least 45 of 50 paired runs per game. In Voting, the difference was less than one paired standard error.

The variance criterion depends on $\gamma$. How much does ABCDS gain by updating its estimate as observations accumulate? We applied the same criterion using the initial estimate of $\gamma$ to select all subsequent batches. Both procedures refitted the model using all 382 observations. Updating $\gamma$ during selection reduced mean MAE by 54.9\% in Voting, 12.3\% in both SquareRoot and Airport, and 6.1\% in Glove (Supplementary Section~\ref{supp-subsec:supp_sim_summaries}).

\begin{table}[!htbp]
\centering

\caption{Mean MAE (sample SD) over 50 runs. Bold entries mark the lowest mean and SD in each game. The last two rows show alternative batch selection rules for ABCDS.}
\label{tab:sim_mae_stagefour}
\begingroup\normalsize
\setlength{\tabcolsep}{1.6pt}
\begin{tabular*}{\linewidth}{@{\extracolsep{\fill}}lrrrr@{}}
\toprule
Method & SquareRoot & Voting & Airport & Glove \\
\midrule
ABCDS & \textbf{0.0313} (\textbf{0.0099}) & \textbf{0.0184} (0.0054) & 0.5209 (\textbf{0.1139}) & \textbf{0.0211} (\textbf{0.0035}) \\
LS & 0.0601 (0.0100) & 0.0304 (0.0057) & 0.9300 (0.1937) & 0.0511 (0.0123) \\
SRS & 0.2135 (0.0377) & 0.0341 (0.0069) & 1.9620 (0.4108) & 0.0594 (0.0142) \\
KernelSHAP & 0.4773 (0.0784) & 0.0277 (\textbf{0.0041}) & 3.8879 (0.7580) & 0.0518 (0.0123) \\
Unbiased-KS & 0.9906 (0.1604) & 0.0751 (0.0128) & 2.0754 (0.4134) & 0.3132 (0.0601) \\
TMCS & 0.2032 (0.0302) & 0.0238 (0.0043) & 1.1877 (0.2593) & 0.0612 (0.0184) \\
ShaplEIG & 0.0558 (0.1126) & 0.0302 (0.0063) & \textbf{0.4101} (0.7675) & 0.0250 (0.0211) \\
\midrule
Random batches & 0.1062 (0.0413) & 0.0192 (0.0061) & 1.4285 (0.5607) & 0.0310 (0.0069) \\
Initial $\hat\gamma$ & 0.0357 (0.0131) & 0.0407 (0.0160) & 0.5941 (0.1225) & 0.0224 (0.0044) \\
\bottomrule
\end{tabular*}
\endgroup
\end{table}

\FloatBarrier
The ABCDS estimates closely reflect the symmetry and dummy-player properties of the games. Across games, the mean absolute difference within a symmetric pair ranges from 0.06\% to 2.13\% of the total game value. The mean absolute estimate for a dummy player ranges from 0.28\% to 1.92\%. We average over three pairs or three dummy players and 50 runs in each game (Supplementary Section~\ref{supp-subsec:empirical_axioms}).

We compare the 95\% marginal credible intervals from ABCDS and ShaplEIG with the corresponding confidence intervals from Unbiased-KS. The other implementations provide only point estimates. To account for both coverage and width, we use the interval score \citep{GR2007}. When the interval contains the true value, its score equals its width. Otherwise, the score includes a penalty proportional to the distance from the true value to the nearer endpoint. Lower scores are better.

\begin{table}[!htbp]
\centering

\caption{Coverage (Cov., \%), mean width, and mean score of 95\% marginal intervals. The lowest mean score in each game is in bold.}
\label{tab:sim_intervals_stagefour}
\begingroup\normalsize
\setlength{\tabcolsep}{2.4pt}
\begin{tabular*}{\linewidth}{@{\extracolsep{\fill}}lrrrrrrrrr@{}}
\toprule
 & \multicolumn{3}{c}{ABCDS} & \multicolumn{3}{c}{ShaplEIG} & \multicolumn{3}{c}{Unbiased-KS} \\
\cmidrule(lr){2-4}\cmidrule(lr){5-7}\cmidrule(lr){8-10}
Game & Cov. & Width & Score & Cov. & Width & Score & Cov. & Width & Score \\
\midrule
SquareRoot & 97.2 & 0.2194 & \textbf{0.2602} & 97.5 & 0.3138 & 0.6659 & 93.1 & 4.6439 & 6.0771 \\
Voting & 89.2 & 0.0755 & \textbf{0.1196} & 32.0 & 0.0229 & 0.8682 & 94.6 & 0.3656 & 0.4588 \\
Airport & 98.5 & 3.4210 & \textbf{3.5836} & 90.9 & 1.0682 & 7.7056 & 92.5 & 9.5568 & 13.9030 \\
Glove & 95.5 & 0.1062 & \textbf{0.1278} & 89.2 & 0.0882 & 0.2406 & 94.3 & 1.5692 & 1.9410 \\
\bottomrule
\end{tabular*}
\endgroup
\end{table}

ABCDS has the lowest mean interval score in all four games at the 95\% level (Table~\ref{tab:sim_intervals_stagefour}) and at the 80\% and 90\% levels (Supplementary Table~\ref{supp-tab:supp_sim_intervals}). At the 95\% level, Unbiased-KS comes closest to nominal coverage in three games, but its intervals are 2.8--21.2 times as wide as those of ABCDS. In Voting, for example, ShaplEIG gives the narrowest intervals, with only 32.0\% coverage. ABCDS raises coverage to 89.2\%, still below the nominal 95\%. Unbiased-KS reaches 94.6\% with intervals nearly five times as wide as those of ABCDS.

\begin{samepage}
To measure the savings from the spectral updates in Section~\ref{subsec:dft_accel}, we timed two implementations of ABCDS on the same machine. We measured overhead from candidate generation through posterior inference, excluding coalition evaluations. We ran each implementation five times on a separate benchmark game at each of three dimensions ($d=20,30,45$). With 45 players and 1,982 evaluations, mean overhead fell from 224 seconds for the version that reconstructs the full inverse to 0.31 seconds for the spectral version.\par
\end{samepage}

For the four games in Table~\ref{tab:sim_mae_stagefour}, mean overhead with spectral updates ranged from 0.064 to 0.076 seconds (two timed runs per game; Supplementary Section~\ref{supp-subsec:supp_cost_scenarios}). If each coalition takes 0.1 seconds to evaluate, ABCDS adds just 0.17\%--0.20\% to the 38.2 seconds needed for 382 evaluations.

\FloatBarrier
\subsection{Case Study 1: Global Feature Importance on WDBC}\label{subsec:wdbc}
The Wisconsin Diagnostic Breast Cancer (WDBC) dataset \citep{WMS1993} contains 30 measurements on each of 569 breast masses. We ask which measurements contribute most to a decision tree's accuracy in classifying the masses as benign or malignant.

We treat the $d=30$ features as players and fix a split of 455 training and 114 test cases. For each coalition $S$, we replace each training feature outside $S$ by a constant, fit the tree, and measure its accuracy $a(S)$ on the unchanged test set. Accuracy rises from 62.3\% with no features to 92.1\% with all 30. The Shapley values for $v(S)=a(S)-a(\varnothing)$ divide this gain among the features. The three largest contributions in the SRS reference account for 26.6\% of the gain (Supplementary Figure~\ref{supp-fig:feature_profiles_stagefive}(a)).

With 872 evaluations, ABCDS reduces mean MAE by 56.4\% relative to TMCS, its closest competitor (Table~\ref{tab:wdbc_results}). Across 50 runs, even the largest MAE for ABCDS is smaller than the smallest MAE for any other method (Supplementary Figure~\ref{supp-fig:real_mae_stagefive}).

The advantage is particularly clear when we use absolute Shapley values to identify the ten most influential features. ABCDS recovers the entire reference set in 90\% of runs, compared with at most 24\% for any other method. In each of the remaining five runs, ABCDS misses just one feature.

\begin{table}[!htbp]
\centering

\caption{Shapley estimation error and Top-10 recovery on WDBC. MAE and SD are in units of $10^{-3}$. The last column counts complete recoveries in 50 repetitions.}
\label{tab:wdbc_results}
\begingroup\normalsize
\begin{tabular*}{\linewidth}{@{\extracolsep{\fill}}lrrrr@{}}
\toprule
Method & Mean MAE & SD & Mean overlap (\%) & All ten \\
\midrule
ABCDS & \textbf{1.633} & \textbf{0.291} & \textbf{99.0} & \textbf{45} \\
LS & 4.050 & 0.657 & 83.8 & 2 \\
SRS & 6.291 & 0.943 & 71.8 & 0 \\
KernelSHAP & 10.480 & 1.348 & 62.6 & 0 \\
Unbiased-KS & 4.693 & 0.614 & 86.4 & 9 \\
TMCS & 3.749 & 0.547 & 89.6 & 12 \\
\bottomrule
\end{tabular*}
\endgroup
\end{table}

\FloatBarrier
\subsection{Case Study 2: Data Valuation on MNIST}\label{subsec:mnist}
Suppose we can check only 300 training images for labeling errors. We use Shapley values to give priority to groups of images that contribute least to reducing prediction error.

The MNIST dataset \citep{LBBH1998} consists of $28\times28$ grayscale images of handwritten digits 0--9. From a pool of 2,250 training images, we draw 1,860 and randomly divide them into $d=31$ groups of 60 images, six per digit. Each group is a player. By construction, all groups have the same expected Shapley value. To introduce differences in label quality, we randomly select five groups and change 10, 20, 30, 40, and 50 labels, respectively, preserving the class counts within each group.

We average pixel intensities in $4\times4$ blocks to obtain 49 features per image. For each nonempty coalition $S$, we pool the images in its groups and fit a multivariate ridge regression with one indicator response per digit.

\begin{samepage}
Let $\mathrm{SSE}(S)$ denote the sum of squared prediction errors across all ten responses on a fixed set of 500 test images. Predicting $0.1$ for each digit gives a total error of $500\times 0.9=450$. We define the coalition value as the proportional reduction in error:
\begin{equation}\label{eq:mnist_value_stagefive}
 v(S)=1-\frac{\mathrm{SSE}(S)}{450},\qquad v(\varnothing)=0.
\end{equation}
\end{samepage}

For each of ten random groupings, we run each method five times with 932 evaluations per run. To select 300 images for review, we rank the groups by increasing estimated Shapley value and take the first five. We apply the same rule to the reference values. In four of the ten reference rankings, a group with unchanged labels ranks fifth and the group with ten errors ranks sixth.

\begin{table}[!htbp]
\centering

\caption{Ranking the 31 MNIST groups by Shapley value. Kendall's $\tau_b$ measures agreement with the full reference ranking. The last two columns count matches for the first five groups.}
\label{tab:mnist_results}
\begingroup\normalsize
\setlength{\tabcolsep}{3pt}
\begin{tabular*}{\linewidth}{@{\extracolsep{\fill}}lrrrr@{}}
\toprule
& & & \multicolumn{2}{c}{Matches in 50 runs} \\
\cmidrule(lr){4-5}
Method & Mean MAE ($10^{-3}$) & Mean Kendall's $\tau_b$ & Same set & Same set and order \\
\midrule
ABCDS & \textbf{0.176} & \textbf{0.959} & \textbf{49} & \textbf{45} \\
LS & 0.766 & 0.792 & 40 & 37 \\
SRS & 5.627 & 0.366 & 4 & 2 \\
KernelSHAP & 12.966 & 0.189 & 0 & 0 \\
Unbiased-KS & 4.407 & 0.387 & 4 & 1 \\
TMCS & 5.657 & 0.354 & 3 & 0 \\
\bottomrule
\end{tabular*}
\endgroup
\end{table}

ABCDS achieves the lowest mean MAE in every grouping, with an overall reduction of 77.0\% relative to LS (Table~\ref{tab:mnist_results}). For the full ranking, Kendall's $\tau_b$ averages 0.959 for ABCDS and 0.792 for LS. Of the 465 pairs of groups, ABCDS reverses the reference order for just 9.6 on average, compared with 48.4 for LS, a reduction of 80\%.

When selecting five groups for review, ABCDS matches the reference set in 49 of 50 runs, compared with 40 for LS. The images selected by ABCDS make up only 16.1\% of the training set but contain 97.5\% of the labeling errors on average (Supplementary Table~\ref{supp-tab:supp_mnist_full}).

\FloatBarrier
\section{Conclusion and Discussion}\label{sec:discussion}
To choose the next batch of coalitions, we need only consider the posterior variance of a single player's Shapley value. With the covariance parameters fixed, each candidate cyclic batch reduces this variance by the same amount for every player. Under the conditions of Corollary~\ref{cor:batch_selection}, the batch that gives the largest reduction also minimizes the worst-case absolute error across players at the next step.

The efficiency axiom gives a recurrence that replaces sums over $2^d$ coalitions with a table of $d$ numbers. Cyclic designs simplify the subsequent updates. After a Fourier transform, a batch of $d$ coalitions adds just one observation to each block, so we can reuse the same matrix factors for all candidates.

The selection rule could also exploit features of the game. In Voting, for example, a player's Shapley value is the probability of casting the deciding vote in a random ordering. We could use the observed wins and losses to identify coalitions near the quota and favor batches that contain them.

The applications suggest a different objective for batch selection. In the WDBC study, exchanging the ranks of the first two features leaves the top ten unchanged, whereas exchanging the ranks of the tenth and eleventh changes the set. On MNIST, a budget of 300 images puts the cutoff between the fifth and sixth groups. For such tasks, we could use the joint posterior to choose batches that minimize the expected number of players incorrectly included in the selected set.

\begin{samepage}
Finally, ABCDS evaluates all $d$ coalitions in a batch before choosing the next one. In large games, we may want to use the first few observations to guide the remaining evaluations. One possibility is to evaluate part of an orbit at each step and restore balance over several steps. The challenge is to keep posterior variances close across players while retaining the computational advantages of complete orbits.
\end{samepage}

\section*{Declaration of Generative AI Use}
The authors used ChatGPT (GPT-6.2 Astra and GPT-6.3 Astra) to improve the clarity of the writing and assist with selected mathematical derivations. They used Codex to help implement the algorithms and run the numerical experiments. The authors take responsibility for the manuscript, including its references.

\section{Disclosure statement}\label{disclosure-statement}
The authors declare that there are no conflicts of interest regarding the publication of this manuscript.

\section{Data Availability Statement}\label{data-availability-statement}
The Wisconsin Diagnostic Breast Cancer (WDBC) and MNIST datasets are publicly available from the UCI Machine Learning Repository (\url{https://doi.org/10.24432/C5DW2B} and \url{https://doi.org/10.24432/C53K8Q}, respectively). The Ames Housing dataset is publicly available from the Journal of Statistics Education (\url{https://jse.amstat.org/v19n3/decock/AmesHousing.txt}).

\section*{Supplementary Material}\label{supplementary-material}
\begin{description}
\item[\hyperlink{supplement.start}{Supplementary document}:] Proofs of the covariance identities and design results, model and implementation details, additional numerical summaries, and the Ames case study.
\end{description}

\section*{Acknowledgements}
This work was supported by the National Natural Science Foundation of China (12501339, 12671309), National Social Science Fund of China (25CTJ029), Humanities and Social Sciences Research Project of the Ministry of Education (24YJA910002), and the Fundamental Research Funds for the Central Universities, LPMC, and KLMDASR.

\phantomsection
\pdfbookmark[1]{References}{references}

\clearpage
\renewcommand{\theHsection}{S\arabic{section}}
\renewcommand{\theHequation}{S\arabic{equation}}
\renewcommand{\theHtable}{S\arabic{table}}
\renewcommand{\theHfigure}{S\arabic{figure}}
\bookmarksetup{startatroot}
\hypertarget{supplement.start}{}
\bookmark[dest=supplement.start,level=0]{Supplementary Materials}
\begin{center}{\LARGE\bfseries Supplementary Materials for\\[0.4em] Structured Experimental Design for\\[0.12em] Bayesian Shapley Value Estimation\par}
\medskip
{\large Zheng Zhou, Robert Mee, Yongdao Zhou, and Wei Zheng\par}
\end{center}
\setcounter{section}{0}
\setcounter{equation}{0}
\setcounter{table}{0}
\setcounter{figure}{0}
\renewcommand{\thesection}{S\arabic{section}}
\renewcommand{\theequation}{S\arabic{equation}}
\renewcommand{\thetable}{S\arabic{table}}
\renewcommand{\thefigure}{S\arabic{figure}}
\section{Proofs}\label{supp-sec:supp_proofs}
\subsection{Axiomatic properties}\label{supp-subsec:supp_axiom_proofs}

\begin{proof}[Proof of Theorem~\ref{thm:efficiency}]
Let $\bm{e}_{S}\in\mathbb{R}^{2^d}$ select the coordinate for coalition $S$. The exact Shapley operator satisfies the algebraic identity
\[
\bm{1}_d^{\prime}\bm{L}
=(\bm{e}_{\mathbb{U}}-\bm{e}_{\emptyset})^{\prime}.
\]
In the shortlex order, this row is $(-1,0,\ldots,0,1)$. Therefore every realization of the coalition process satisfies
\[
\bm{1}_d^{\prime}\bm{\Phi}
=\bm{1}_d^{\prime}\bm{L}\bm{V}
=V(\mathbb{U})-V(\emptyset).
\]
After conditioning on noiseless observations of both endpoints, the right side is the known constant $v(\mathbb{U})-v(\emptyset)$. Taking its conditional expectation gives
\begin{equation}
\label{supp-eq:est-efficency}
\sum_{i=1}^{d}\hat{\Phi}_{D,\gamma,i}(\bm{V}_D)
=v(\mathbb{U})-v(\emptyset).
\end{equation}
\end{proof}

\begin{proof}[Proof of Theorem~\ref{thm:additivity}]
Fix $D$ and $\gamma$ under the stated rank conditions, and define
\[
\bm{K}_D=(\bm{F}_D^{\prime}\bm{R}_D^{-1}\bm{F}_D)^{-1}
\bm{F}_D^{\prime}\bm{R}_D^{-1},
\qquad
\bm{M}_D=\bm{L}\bm{F}\bm{K}_D
+\bm{W}_D\bm{R}_D^{-1}(\bm{I}_n-\bm{F}_D\bm{K}_D).
\]
Here $\bm{K}_D$ is $(d+1)\times n$ and $\bm{M}_D$ is $d\times n$. Substitution of the generalized least-squares estimate $\hat{\bm{\beta}}=\bm{K}_D\bm{y}$ into the posterior mean gives
\[
\hat{\bm{\Phi}}_{D,\gamma}(\bm{y})=\bm{M}_D\bm{y}.
\]
For the common fixed value of $\gamma$, neither matrix depends on $\bm{y}$. Hence
\[
\bm{M}_D(a_1\bm{y}_1+a_2\bm{y}_2)
=a_1\bm{M}_D\bm{y}_1+a_2\bm{M}_D\bm{y}_2,
\]
which proves the claim.
\end{proof}

\begin{proof}[Proof of Theorem~\ref{thm:symmetry}]
Use the matrix $\bm{M}_D$ from the proof of Theorem~\ref{thm:additivity}. Let $\bm{P}$ be the $d\times d$ transposition matrix, so that $\bm{P}^{\prime}=\bm{P}=\bm{P}^{-1}$, and put $\widetilde{\bm{P}}=\operatorname{diag}(1,\bm{P})$. For the column-permuted design $D\bm{P}$, the additive trend and the distance-based correlation satisfy
\[
\bm{F}_{D\bm{P}}=\bm{F}_D\widetilde{\bm{P}},
\qquad
\bm{R}_{D\bm{P}}=\bm{R}_D,
\qquad
\bm{W}_{D\bm{P}}=\bm{P}\bm{W}_D.
\]
The last identity follows by reindexing the coalitions in each Shapley sum: exchanging the two coordinates preserves the correlation distances and exchanges the corresponding Shapley weights. Moreover, $\bm{L}\bm{F}=(\bm{0},2\bm{I}_d)$ gives
\[
\bm{L}\bm{F}\widetilde{\bm{P}}=\bm{P}\bm{L}\bm{F}.
\]
Consequently, $\bm{K}_{D\bm{P}}=\widetilde{\bm{P}}\bm{K}_D$, and substitution into the definition of $\bm{M}_D$ yields
\begin{equation}
\label{supp-eq:col_swap}
\bm{M}_{D\bm{P}}=\bm{P}\bm{M}_D.
\end{equation}
For an $n\times n$ row permutation matrix $\bm{J}$, the corresponding identities are
\[
\bm{F}_{\bm{J}D}=\bm{J}\bm{F}_D,
\qquad
\bm{R}_{\bm{J}D}=\bm{J}\bm{R}_D\bm{J}^{\prime},
\qquad
\bm{W}_{\bm{J}D}=\bm{W}_D\bm{J}^{\prime}.
\]
They give $\bm{K}_{\bm{J}D}=\bm{K}_D\bm{J}^{\prime}$ and
\begin{equation}
\label{supp-eq:row_swap}
\bm{M}_{\bm{J}D}=\bm{M}_D\bm{J}^{\prime}.
\end{equation}
The assumed equality $D\bm{P}=\bm{J}D$ now implies
\begin{equation}
\label{supp-eq:mapping_equiv}
\bm{P}\bm{M}_D=\bm{M}_D\bm{J}^{\prime}.
\end{equation}
Game symmetry implies $v(S)=v(\pi S)$ for every coalition $S$, where $\pi$ exchanges $i$ and $j$: coalitions containing both or neither player are unchanged, while those containing exactly one have equal values by assumption. Thus
\begin{equation}
\label{supp-eq:vd1}
\bm{V}_{D\bm{P}}=\bm{V}_D,
\end{equation}
whereas reordering the observed coalitions gives
\begin{equation}
\label{supp-eq:vd2}
\bm{V}_{D\bm{P}}=\bm{V}_{\bm{J}D}=\bm{J}\bm{V}_D.
\end{equation}
It follows that
\begin{equation}
\label{supp-eq:obs_invar}
\bm{J}^{\prime}\bm{V}_D=\bm{V}_D.
\end{equation}
Combining these identities gives
\[
\bm{P}\hat{\bm{\Phi}}_{D,\gamma}(\bm{V}_D)
=\bm{P}\bm{M}_D\bm{V}_D
=\bm{M}_D\bm{J}^{\prime}\bm{V}_D
=\hat{\bm{\Phi}}_{D,\gamma}(\bm{V}_D).
\]
The $i$-th and $j$-th components are therefore equal.
\end{proof}

\begin{proof}[Proof of Corollary~\ref{cor:universal_symmetry}]
Suppose first that the row set of $D$ is invariant under every player permutation. If it contains a row representing a coalition $S$ of size $k$, then it must contain the row representing $\pi S$ for every player permutation $\pi$. Every coalition of size $k$ can be obtained this way, so the entire size-$k$ layer is included.

Conversely, a player permutation preserves coalition size and is a bijection on each complete size layer. It therefore maps a union of complete size layers onto itself. Because the design has distinct rows, this set equality can be written as $D\bm{P}_{\pi}=\bm{J}_{\pi}D$ for a row permutation matrix $\bm{J}_{\pi}$. In particular, the design is invariant under every transposition. Conversely, invariance under every transposition implies invariance under every player permutation because transpositions generate the symmetric group. Theorem~\ref{thm:symmetry} therefore applies to every pair of symmetric players whenever the model and rank conditions hold.
\end{proof}

\subsection{Covariance identities}\label{supp-subsec:supp_covariance_proofs}

\begin{proof}[Proof of Theorem~\ref{the:cross_collapse}]
Fix a player $i$. Grouping the terms of $W_{iS}$ as in Equation~\eqref{eq:shapleyvalue2} gives
\[
 W_{iS}=\frac{1}{d}\sum_{T\subseteq\mathbb U\setminus\{i\}}
 \binom{d-1}{|T|}^{-1}\{R(T\cup\{i\},S)-R(T,S)\}.
\]
Changing the membership of $i$ in $S$ interchanges the two kernel values in every summand. For any permutation $\pi$ of the players, changing variables from $T$ to $\pi(T)$ gives $W_{\pi(i),\pi(S)}=W_{iS}$. Thus $W_{iS}=x_i^S\Lambda(|S\setminus\{i\}|)$ for a sequence independent of $i$. Complementing both arguments preserves the kernel, whereas $l_i(T^c)=-l_i(T)$. It follows that $W_{i,S^c}=-W_{iS}$, giving $\Lambda(d-1-a)=\Lambda(a)$.

Let $\bm e_S$ denote the coordinate vector for coalition $S$. The efficiency identity $\bm1_d'\bm L=\bm e_{\mathbb U}'-\bm e_{\emptyset}'$ follows by telescoping along each permutation. Multiplication by $\bm R\bm e_S$ gives, for $s=|S|$,
\[
 s\Lambda(s-1)-(d-s)\Lambda(s)=r_{d-s}-r_s,
\]
where terms with zero coefficients are omitted. Taking $s=0$ and then increasing $s$ to $\lfloor(d-1)/2\rfloor$ gives Equation~\eqref{eq:lambda_lookup}. On this range, the multiplier $s/(d-s)$ of the previous value is at most one.
\end{proof}

\begin{proof}[Proof of Theorem~\ref{the:prior_collapse}]
The kernel is unchanged by player relabeling and the Shapley operator permutes the contributions accordingly. Thus $\bm K_\Phi=\bm L\bm R\bm L'$ is invariant under every simultaneous permutation of its rows and columns. All diagonal entries are equal, as are all off-diagonal entries. For $i\notin T$, Theorem~\ref{the:cross_collapse} gives
\[
 W_{i,T\cup\{i\}}-W_{iT}=2\Lambda(|T|).
\]
For each $a$, the $\binom{d-1}{a}$ terms with $|T|=a$ have total weight $1/d$ in Equation~\eqref{eq:shapleyvalue2}. Applying Equation~\eqref{eq:shapleyvalue2} to row $i$ of $\bm W$ gives $\nu=2\sum_a\Lambda(a)/d$. Finally,
\[
 \bm K_\Phi\bm1_d
 =\bm W(\bm e_{\mathbb U}-\bm e_{\emptyset})
 =2\Lambda(0)\bm1_d .
\]
Thus $\nu+(d-1)c=2\Lambda(0)$, which gives the stated expression for $c$.
\end{proof}

\subsection{Cyclic designs, batch selection, and spectral decomposition}\label{supp-subsec:supp_design_proofs}

\begin{proof}[Proof of Theorem~\ref{thm:equal_variance}]
\label{supp-the:sd}
Fix the admissible hyperparameters, and write $\bm\Sigma(D)$ for the posterior covariance in the main text. We first establish covariance equivariance under an arbitrary coordinate permutation matrix $\bm P$. Set
\[
\bm A=\bm L\bm F=(\bm0,2\bm I_d),\quad
\bm H=\operatorname{diag}(1,\bm P),\quad
\bm G_D=\bm F_D'\bm R_D^{-1}\bm F_D,\quad
\bm Q_D=\bm A-\bm W_D\bm R_D^{-1}\bm F_D.
\]
Distance invariance and the Shapley operator's relabeling property give
\[
\bm R_{D\bm P}=\bm R_D,\qquad
\bm F_{D\bm P}=\bm F_D\bm H,\qquad
\bm W_{D\bm P}=\bm P'\bm W_D.
\]
For the last identity, the Shapley vector of the function $\bm x\mapsto R(\bm x,\bm z\bm P)$ equals $\bm P'$ times that of $\bm x\mapsto R(\bm x,\bm z)$, by changing coalition labels in the Shapley sum. The prior covariance $\bm K_\Phi=\bm L\bm R\bm L'$ similarly satisfies $\bm P'\bm K_\Phi\bm P=\bm K_\Phi$. Since $\bm P'\bm A\bm H=\bm A$, it follows that
\[
\bm G_{D\bm P}=\bm H'\bm G_D\bm H,\qquad
\bm Q_{D\bm P}=\bm P'\bm Q_D\bm H.
\]
Substitution in the posterior covariance formula yields
\begin{equation}
\label{supp-eq:proof_prior_sym}
\bm\Sigma(D\bm P)=\bm P'\bm\Sigma(D)\bm P.
\end{equation}
All inverses exist under the correlation model and rank condition in Section~\ref{subsec:beyesianmodel} of the main text. For any row permutation matrix $\bm J$, the transformations
$\bm R_{\bm JD}=\bm J\bm R_D\bm J'$,
$\bm F_{\bm JD}=\bm J\bm F_D$, and
$\bm W_{\bm JD}=\bm W_D\bm J'$
give $\bm\Sigma(\bm JD)=\bm\Sigma(D)$ by the same covariance formula. Applying this to $D\bm P_\tau=\bm P_\rho D$ gives
\begin{equation}
\label{supp-eq:proof_cyclic}
\bm P_\tau'\bm\Sigma(D)\bm P_\tau=\bm\Sigma(D).
\end{equation}
The action of a full cycle is transitive on the coordinates, so its conjugation permutes every diagonal entry through all $d$ positions. Therefore
\begin{equation}
\label{supp-eq:proof_recurrence}
\Sigma(D)_{11}=\cdots=\Sigma(D)_{dd}.
\end{equation}
Endpoint rows are fixed under coordinate permutations, so the same argument includes both endpoints.
\end{proof}

\begin{proof}[Proof of Corollary~\ref{cor:batch_selection}]
Fix $\gamma$ throughout. We first characterize the games consistent with the observations for any design $D$ containing the empty coalition and satisfying $\operatorname{rank}(\bm F_D)=d+1$. Define
\[
 q(\bm v)=\min_{\bm\beta}\|\bm v-\bm F\bm\beta\|_{\bm R^{-1}}^2
 =\bm v'\bm K\bm v,\qquad
 \bm K=\bm R^{-1}-\bm R^{-1}\bm F
 (\bm F'\bm R^{-1}\bm F)^{-1}\bm F'\bm R^{-1},
\]
where $\|\bm h\|_{\bm R^{-1}}^2=\bm h'\bm R^{-1}\bm h$. For fixed $\bm\beta$, minimizing over the unobserved entries of $\bm v$ gives the squared residual norm
$(\bm y-\bm F_D\bm\beta)'\bm R_D^{-1}(\bm y-\bm F_D\bm\beta)$
by the Schur complement formula. Minimizing over $\bm\beta$ gives
\[
 \min_{\bm v_D=\bm y}q(\bm v)=\bm y'\bm P_\gamma\bm y.
\]

Let $\bm u$ attain this minimum, and let $\bm J$ consist of the columns of the identity matrix corresponding to the unobserved coalitions. Write $\bm v=\bm u+\bm J\bm z$. Since $\ker(\bm K)=\operatorname{col}(\bm F)$ and $\bm F_D$ has full column rank, no nonzero vector in $\operatorname{col}(\bm J)$ belongs to $\ker(\bm K)$. Hence $\bm G=\bm J'\bm K\bm J$ is positive definite. The first-order condition $\bm J'\bm K\bm u=\bm0$ gives
\[
 q(\bm u+\bm J\bm z)=\bm y'\bm P_\gamma\bm y+\bm z'\bm G\bm z .
\]
Thus the feasible games correspond exactly to $\bm z'\bm G\bm z\le\delta_D^2$. They all satisfy $v(\emptyset)=0$ because the empty coalition is observed.

The same quadratic form determines the posterior. At unit process variance, integrating the Gaussian likelihood over $\bm\beta$ with the flat prior gives a conditional density for $\bm z$ proportional to $\exp\{-q(\bm u+\bm J\bm z)/2\}$. Thus $\bm z\mid\bm y\sim\mathcal N(\bm0,\bm G^{-1})$. The posterior mean and covariance in Equations~\eqref{eq:postmean} and~\eqref{eq:postcov} are therefore
\[
 \bm\mu_D=\bm L\bm u,\qquad
 \bm\Sigma_D(\gamma)=\bm L\bm J\bm G^{-1}\bm J'\bm L'.
\]
For $s_i^2=\{\bm\Sigma_D(\gamma)\}_{ii}$, the largest possible absolute deviation of player $i$'s Shapley value from $\mu_{D,i}$ is
\[
 \sup_{\bm z'\bm G\bm z\le\delta_D^2}|\bm l_i'\bm J\bm z|
 =\delta_D\|\bm G^{-1/2}\bm J'\bm l_i\|_2=\delta_Ds_i.
\]
Both signs are attained by symmetry of the ellipsoid. Taking the maximum over players gives, for every estimate $\bm a\in\mathbb R^d$,
\begin{equation}\label{supp-eq:conditional_error}
 \sup_{\substack{\bm v\in\mathcal V_\gamma(r)\\\bm v_D=\bm y}}
 \|\bm a-\bm L\bm v\|_\infty
 =\max_i\big\{|a_i-\mu_{D,i}|+\delta_Ds_i\big\}.
\end{equation}
If all coalitions are observed, this identity holds directly with $\bm\mu_D=\bm L\bm v$ and $s_i=0$. For a cyclic design, Theorem~\ref{thm:equal_variance} gives $s_i=\sqrt{\mathcal A_\gamma(D)}$ for every $i$. The right-hand side then equals $\|\bm a-\bm\mu_D\|_\infty+\delta_D\sqrt{\mathcal A_\gamma(D)}$, uniquely minimized at $\bm a=\bm\mu_D$.

Now fix an extension $D^+$ and let $s_{\max}^+$ be the largest posterior standard deviation at unit scale for this design. For any feasible expanded observations $\bm y^+$, imposing these additional values cannot decrease the minimum of $q$. Hence $\delta_{D^+}\le\delta_D$. By Equation~\eqref{supp-eq:conditional_error}, the posterior mean based on $\bm y^+$ has worst-case error at most $\delta_Ds_{\max}^+$.

For the reverse inequality, take $\bm y^+=\bm u_{D^+}$. The original minimizer $\bm u$ is still feasible, so $\delta_{D^+}=\delta_D$. All games consistent with these expanded observations give the same estimate $T(\bm y^+)$. Applying Equation~\eqref{supp-eq:conditional_error} to this estimate shows that its worst-case error is at least $\delta_Ds_{\max}^+$. For a cyclic extension, $s_{\max}^+=\sqrt{\mathcal A_\gamma(D^+)}$ by Theorem~\ref{thm:equal_variance}, as required.
\end{proof}

\begin{proof}[Proof of Proposition~\ref{pro:bd}]
\label{supp-pr:bd}
Right multiplication by $\bm P_\tau$ leaves the two endpoint rows unchanged and sends the ordered blocks $(B,B\bm P_\tau,\ldots,B\bm P_\tau^{d-1})$ to $(B\bm P_\tau,\ldots,B\bm P_\tau^{d-1},B)$, since $\bm P_\tau^d=\bm I_d$. A row permutation restores the original order. Thus the matrix is cyclic whenever its rows are distinct, and its number of rows is $n=2+dm$.
\end{proof}

\begin{proof}[Proof of Theorem~\ref{the:bd}]
The row set of $D$ is closed under right multiplication by $\bm P_\tau$ and hence is a disjoint union of orbits. The length of each orbit divides $d$, because $\bm P_\tau^d=\bm I_d$. For prime $d$, each orbit has length $1$ or $d$. A row fixed by a full cycle must have all coordinates equal, so the only length-$1$ orbits are the two endpoints. All other rows therefore partition into disjoint orbits of length $d$. Selecting one representative from each gives a base matrix $B$ with $m=(n-2)/d$ rows. Reordering by the shift index gives exactly the displayed construction in the theorem.
\end{proof}

\begin{proof}[Proof of Theorem~\ref{the:tau}]
\label{supp-the:tau}
Any two full cycles of the same length are conjugate: labeling the successive coordinates of the first cycle by those of the second supplies a permutation matrix $\bm P$ such that
\begin{equation}
\label{supp-eq:proof_conjugate}
\bm P_{\tau_1}\bm P=\bm P\bm P_{\tau_2}.
\end{equation}
Set $B_2=B_1\bm P$ and $D_2=D_1\bm P$. The endpoint rows are unchanged, and
\[
(B_1\bm P_{\tau_1}^{k})\bm P
=(B_1\bm P)\bm P_{\tau_2}^{k}
=B_2\bm P_{\tau_2}^{k}.
\]
Hence $D_2$ is generated by $(\tau_2,B_2)$, with the same distinctness and rank properties. At the same hyperparameters, Equation~\eqref{supp-eq:proof_prior_sym} gives $\bm\Sigma(D_2)=\bm P'\bm\Sigma(D_1)\bm P$. Theorem~\ref{thm:equal_variance} makes the diagonal of $\bm\Sigma(D_1)$ constant, so the common posterior variance is unchanged. No step requires $d$ to be prime.
\end{proof}

\begin{proof}[Proof of Proposition~\ref{prop:orbit_purify}]
If $b_2=b_1\bm P_\tau^j$, then
\[
[b_2]=\{b_1\bm P_\tau^{j+k}:0\leq k<d\}=[b_1],
\]
because addition of $j$ permutes the residue classes modulo $d$. Orbits of a group action are either equal or disjoint: an element common to two orbits gives a shift mapping one representative to the other. Thus one representative per selected orbit generates the same row set. Within a base row's $d$ shifts, distinctness is equivalent to an orbit of length $d$. Two such groups overlap exactly when their representatives belong to the same orbit, and an endpoint representative repeats an endpoint row. Hence the construction has no duplicate rows if and only if its base rows represent distinct length-$d$ nonendpoint orbits, proving the stated search restriction.
\end{proof}

\begin{proof}[Proof of Theorem~\ref{thm:dft_diag}]
Number the player positions from $0$ to $d-1$ in cycle order and take all shift indices modulo $d$. Write $b_a$ for base row $a$ and $s_a$ for its coalition size. Row $(u,a)$ of the design has entry $b_{a,j-u}$ in position $j$. Order the rows by shift, then by base row, followed by the empty and full coalitions. Apply $\operatorname{diag}(\bm U\otimes\bm I_t,\bm I_2)$ to the observations and group the two endpoints with frequency zero. Denote this transformation, including the reordering, by $\bm T$. We use $\bm U$ for both the main-effect coefficients and the Shapley vector. All covariances in the proof are at unit process variance, with conjugation of the second argument.

Let $\bm H_h$ be the $t\times t$ matrix of correlations between the base rows and the rows shifted by $h$. Simultaneous shifts preserve distance, so the correlation block for shifts $u,v$ is $\bm H_{v-u}$. The $(k,\ell)$ block of its Fourier transform is
\[
 \frac1d\sum_{u,v=0}^{d-1}\omega^{ku-\ell v}\bm H_{v-u}
 =\mathbf1\{k=\ell\}\widetilde{\bm H}_k,\qquad
 \widetilde{\bm H}_k=\sum_{h=0}^{d-1}\omega^{-kh}\bm H_h.
\]
The correlation of each endpoint with an orbit is constant across shifts. Hence the diagonal blocks of $\bm T\bm R_D\bm T^*$ are $\bm K_k=\widetilde{\bm H}_k$ for $k\ne0$ and
\[
 \bm K_0=
 \begin{pmatrix}\widetilde{\bm H}_0&\bm E\\
 \bm E'&\bm R_e\end{pmatrix},
 \qquad \bm E_{a,:}=\sqrt d\,(r_{s_a},r_{d-s_a}),\qquad
 \bm R_e=\begin{pmatrix}1&r_d\\r_d&1\end{pmatrix},
\]
using the correlations $r_s$ in Section~\ref{subsec:cross_collapse} of the main text.

For the main effects the corresponding calculation is
\[
 \frac1d\sum_{u,j=0}^{d-1}\omega^{ku-\ell j}b_{a,j-u}
 =\mathbf1\{k=\ell\}f_{ka},\qquad
 f_{ka}=\sum_{j=0}^{d-1} b_{aj}\omega^{-kj}.
\]
Thus $\bm T\bm F_D\operatorname{diag}(1,\bm U^*)$ has a single trend column $\bm X_k=\bm f_k=(f_{ka})_{a=1}^t$ at each $k\ne0$. The intercept and the constant main-effect direction occur together at frequency zero, with
\[
 \bm X_0=
 \begin{pmatrix}\sqrt d\,\bm1_t&2\bm s-d\bm1_t\\
 1&-\sqrt d\\1&\sqrt d\end{pmatrix},\qquad
 \bm s=(s_1,\ldots,s_t)'.
\]
The endpoint rows give $\bm X_0$ rank two. Hence $\bm F_D$ has full column rank if and only if $\bm f_k\ne\bm0$ for every $k\ne0$.

For a coalition with coded row $\bm x'$ in orbit $a$, Theorem~\ref{the:cross_collapse} gives the corresponding column of $\bm W_D$ as $p_a\bm x+q_a\bm1_d$, where
\[
 p_a=\{\Lambda(s_a-1)+\Lambda(s_a)\}/2,\qquad
 q_a=\{\Lambda(s_a-1)-\Lambda(s_a)\}/2 .
\]
The constant term contributes only at frequency zero. The preceding calculation for the main effects now gives the nonzero-frequency rows of $\bm U\bm W_D\bm T^*$: row $k$ vanishes outside block $k$, where it equals
$\bm w_k=\bm f_k^*\operatorname{diag}(p_1,\ldots,p_t)$.
By Proposition~\ref{pro:LF} and Theorem~\ref{the:prior_collapse}, the trend multiplier and prior variance of $\psi_k$ are $2$ and $\nu-c$, respectively, for each $k\ne0$.

All products in Equations~\eqref{eq:postmean} and~\eqref{eq:postcov} therefore separate by frequency. The two observed endpoints fix $\psi_0$ by Theorem~\ref{thm:efficiency}. Transforming back gives the asserted mean and covariance. The trace is unchanged by the unitary transformation, which gives the common variance. For real data the coefficients at $k$ and $d-k$ are conjugate; the calculation is a change of coordinates in the original real Gaussian model.
\end{proof}

\section{Posterior Inference and Leave-One-Out Identities}
\label{supp-sec:supp_loo}
We use the model in main-text Section~\ref{subsec:beyesianmodel}, and write $\bm y=\bm V_D$, $\bm R=\bm R_D$, $\bm F=\bm F_D$, and $p=d+1$, with $\operatorname{rank}(\bm F)=p$. The correlation and scale parameters remain fixed except in the REML calculation below.

\paragraph{Integration over the trend.}
Put $\bm A=\bm F'\bm R^{-1}\bm F$. The Gaussian likelihood and flat prior give
\[
\bm\beta\mid\bm y,\gamma,\sigma^2
\sim\mathcal N(\hat{\bm\beta},\sigma^2\bm A^{-1}),
\qquad
\hat{\bm\beta}=\bm A^{-1}\bm F'\bm R^{-1}\bm y.
\]
Denote the full-coalition matrices by $\bm F_{\mathrm{all}}$ and $\bm R_{\mathrm{all}}$. Conditional on $\bm\beta$, the Shapley posterior mean is $\bm W_D\bm R^{-1}\bm y+\bm Q\bm\beta$, where
\[
\bm Q=\bm L\bm F_{\mathrm{all}}-\bm W_D\bm R^{-1}\bm F,
\]
and its covariance is $\sigma^2(\bm L\bm R_{\mathrm{all}}\bm L'-\bm W_D\bm R^{-1}\bm W_D')$. The laws of total expectation and covariance give main-text Equations~\eqref{eq:postmean}--\eqref{eq:postcov}, including the trend-uncertainty term $\sigma^2\bm Q\bm A^{-1}\bm Q'$. For an additive game, $\bm y=\bm F\bm b$ gives $\hat{\bm\beta}=\bm b$ and zero residual; $\bm L\bm F_{\mathrm{all}}=(\bm0,2\bm I_d)$ then gives its exact Shapley vector.

\paragraph{The residual precision matrix.}
Define
\[
\bm P=\bm R^{-1}-\bm R^{-1}\bm F
(\bm F'\bm R^{-1}\bm F)^{-1}\bm F'\bm R^{-1}.
\]
Then $\bm P\bm F=\bm0$ and $\bm P\bm R\bm P=\bm P$. The matrix $\bm P$ is positive semidefinite with null space $\operatorname{col}(\bm F)$, so $P_{ii}=0$ if and only if the coordinate vector $\bm e_i$ belongs to this space. This is equivalent to $\operatorname{rank}(\bm F_{-i})<p$: a nonzero $\bm b$ with $\bm F_{-i}\bm b=0$ makes $\bm F\bm b$ a nonzero multiple of $\bm e_i$, and conversely. Thus $P_{ii}>0$ is equivalent to full column rank after deleting row $i$.

\paragraph{Leave-one-out prediction and variance.}
For $P_{ii}>0$, set $\bm a_i=\bm P\bm e_i/P_{ii}$. Since $(\bm a_i)_i=1$ and $\bm F'\bm a_i=0$, $\bm a_i'\bm y$ is the error of a linear unbiased predictor of $y_i$ based on $\bm y_{-i}$. Any other error vector with these properties has the form $\bm a_i+\bm h$, where $h_i=0$ and $\bm F'\bm h=0$. The identity
\[
\bm R\bm a_i=\frac1{P_{ii}}
\left\{\bm e_i-\bm F(\bm F'\bm R^{-1}\bm F)^{-1}\bm F'\bm R^{-1}\bm e_i\right\}
\]
gives $\bm h'\bm R\bm a_i=0$. Hence $\bm a_i$ minimizes the error variance, yielding
\begin{equation}
\label{supp-eq:uk_loo_identity}
y_i-\hat y_{-i}=\bm a_i'\bm y
=\frac{(\bm P\bm y)_i}{P_{ii}},
\qquad
s_{-i}^2=\bm a_i'\bm R\bm a_i=\frac1{P_{ii}}.
\end{equation}
Substitution gives the LOOCV scale in main-text Equation~\eqref{eq:sigmahat_loocv}. The trend is refitted after each deletion while the correlation parameter remains fixed. Section~\ref{supp-subsec:spectral_fit} gives the corresponding calculation for cyclic designs.

\paragraph{Residual contrasts and correlation fitting.}
Let $r=n-p>0$, and let $\bm K\in\mathbb R^{n\times r}$ have orthonormal columns spanning the orthogonal complement of $\operatorname{col}(\bm F)$. The contrasts $\bm z=\bm K'\bm y$ have covariance $\sigma^2\bm C_\gamma$, where $\bm C_\gamma=\bm K'\bm R_D(\gamma)\bm K$. Profiling out the scale gives twice the negative restricted log-likelihood, up to constants independent of $\gamma$,
\[
r\log\left(\frac{\bm z'\bm C_\gamma^{-1}\bm z}{r}\right)
+\log|\bm C_\gamma|.
\]
The identities
\[
\bm z'\bm C_\gamma^{-1}\bm z=\bm y'\bm P_\gamma\bm y,
\qquad
|\bm C_\gamma|
=\frac{|\bm R_D(\gamma)|\,|\bm F'\bm R_D(\gamma)^{-1}\bm F|}{|\bm F'\bm F|}
\]
show its equivalence to main-text Equation~\eqref{gammahat}. For $r=1$ and $z\ne0$ the profile is constant in $\gamma$; $\bm z=\bm0$ gives a degenerate scale fit.

\paragraph{Comparing and ranking players.}
Let $\bm\mu_D$ and $\bm C_D$ be the posterior mean and covariance at the fitted parameters. For players $i$ and $j$, set $s_{ij}^2=C_{D,ii}+C_{D,jj}-2C_{D,ij}$. Then
\[
\Phi_i-\Phi_j\mid\bm{V}_D
\sim\mathcal{N}(\mu_{D,i}-\mu_{D,j},s_{ij}^2).
\]
If $s_{ij}^2>0$, the conditional probability that $\Phi_i>\Phi_j$ is
\begin{equation}
\label{supp-eq:pairwise}
\Pr(\Phi_i>\Phi_j\mid\bm{V}_D)
=\Phi_{\mathrm{std}}\left(\frac{\mu_{D,i}-\mu_{D,j}}{s_{ij}}\right),
\end{equation}
where $\Phi_{\mathrm{std}}$ is the standard normal c.d.f.

Joint posterior draws $\bm{\Phi}^{(1)},\ldots,\bm{\Phi}^{(M)}$ can be used for ranking summaries. For example, the probability that player $i$ has the largest Shapley value is approximated by
\begin{equation}
\label{supp-eq:rank}
\Pr\left(\Phi_i=\max_j\Phi_j\mid\bm{V}_D\right)
\approx\frac{1}{M}\sum_{m=1}^{M}
\mathbf{1}_{\{\Phi_i^{(m)}=\max_j\Phi_j^{(m)}\}}.
\end{equation}
Likewise, the fraction of draws in which player $i$ ranks among the top $k$ estimates the posterior probability of Top-$k$ membership.

\section{Spectral Inference and Updates}
\label{supp-sec:supp_algebraic}

We use the blocks in the proof of Theorem~\ref{thm:dft_diag}. At frequency zero, append the two endpoint values to $\bm z_0$. All formulas below use unit process variance and a fixed $\gamma$. We sum over all $d$ frequencies. In computation we retain only $0\le k\le\lfloor d/2\rfloor$ and count each conjugate pair twice, with weight one at zero and, for even $d$, at $d/2$.

\subsection{Removing the trend}
Suppress the frequency index and write $\bm K,\bm X,\bm z$ for the observation covariance, trend matrix and data in a block. Let $\bm E_p$ and $\bm E_r$ select a set of pivot rows and the remaining rows, respectively, with $\bm X_p=\bm E_p\bm X$ square and nonsingular. At frequency zero take the two endpoints; at other frequencies choose a row maximizing $|f_{ka}|$. Set
\[
 \bm J=\bm X_p^{-1}\bm E_p,\qquad
 \bm C=\bm E_r(\bm I-\bm X\bm J),\qquad
 \bm M=\bm C\bm K\bm C^*=\bm A\bm A^* .
\]
Since $\bm J\bm X=\bm I$ and $\bm C\bm X=\bm0$, $\bm C\bm z$ removes the trend. Its covariance is positive definite because $\bm C$ contains an identity submatrix. The lower triangular Cholesky factor $\bm A$ has order $t$ at frequency zero and $t-1$ elsewhere.

For $k\ne0$, write $\bm w=\bm w_k$, $\bm\tau=2\bm J$, and let $Y=\psi_k-\bm\tau\bm z$. Both $Y$ and $\bm C\bm z$ have zero trend. Their cross-covariance and the variance of $Y$ are
\[
 \bm g=(\bm w-\bm\tau\bm K)\bm C^*,\qquad
 v_Y=\nu-c-2\operatorname{Re}(\bm w\bm\tau^*)+\bm\tau\bm K\bm\tau^* .
\]
Writing $\bm a=\bm A^{-1}\bm C\bm z$ and $\bm q=\bm A^{-1}\bm g^*$ gives
\[
 m_k=\bm\tau\bm z+\bm q^*\bm a,\qquad u_k=v_Y-\bm q^*\bm q .
\]
Indeed, every linear predictor that reproduces the trend has the form $\bm\tau\bm z+\bm l\bm C\bm z$. The prediction error is orthogonal to $\bm C\bm z$ precisely when $\bm l=\bm g\bm M^{-1}$. This gives the universal-kriging predictor and its error variance, including the uncertainty from estimating the trend.

\subsection{Variance reduction and sequential updates}
\label{supp-subsec:gain}
At each frequency, let $\eta$ denote the trend row of the new observation $Z=Z_k(b)$. With the same pivots, the new contrast is $x=Z-\eta\bm J\bm z$. Write
\[
 \bm h=\operatorname{Cov}(\bm C\bm z,x),\qquad
 \bm l=\bm A^{-1}\bm h,\qquad
 S_k(b)=\operatorname{Var}(x)-\bm l^*\bm l .
\]
These covariances use the blocks in Section~\ref{supp-subsec:supp_design_proofs} with the candidate row appended. In particular, $\operatorname{Var}(Z)$ at a fixed trend is the corresponding diagonal entry of the enlarged $\bm K_k$, obtained by transforming the correlations of the new orbit with its shifts. The Schur complement $S_k(b)$ is positive since the enlarged contrasts have full row rank. For $k\ne0$, the remaining cross-covariance between the target and the new observation is
\[
 B_k(b)=\operatorname{Cov}(Y,x)-\bm q^*\bm l .
\]
These formulas condition on the existing contrasts and do not use the value of $Z$. Equivalently, applying the Fourier transform to the real conditional covariance of the new orbit gives the diagonal entries $S_k(b)$, and the transformed conditional cross-covariance with the Shapley vector has entries $B_k(b)$, with $B_0(b)=0$. The Gaussian conditional covariance formula thus subtracts $|B_k(b)|^2/S_k(b)$ from $u_k$, proving Equation~\eqref{eq:batch_gain}.

Once the new orbit is observed, put $e=x-\bm l^*\bm a$. At fixed $\gamma$, the new Cholesky factor and standardized contrasts are
\[
 \bm A^+=\begin{pmatrix}\bm A&\bm0\\\bm l^*&\sqrt{S_k(b)}\end{pmatrix},
 \qquad
 \bm a^+=\begin{pmatrix}\bm a\\ e/\sqrt{S_k(b)}\end{pmatrix}.
\]
For $k\ne0$, append $\overline{B_k(b)}/\sqrt{S_k(b)}$ to $\bm q$. This gives $m_k^+=m_k+B_k(b)e/S_k(b)$. The zero-frequency factor is extended in the same way for parameter estimation, with the two endpoints retained as pivots.

\subsection{REML and leave-one-out calibration}
\label{supp-subsec:spectral_fit}
For each frequency, the residual precision block and determinant identity are
\[
 \bm P_k=\bm C_k^*\bm M_k^{-1}\bm C_k,\qquad
 \det\bm K_k\,\det(\bm X_k^*\bm K_k^{-1}\bm X_k)
 =|\det\bm X_{p,k}|^2\det\bm M_k .
\]
For the first identity, both sides of the transformed residual precision formula in Equation~\eqref{eq:residual_precision} annihilate $\bm X_k$ and map $\bm K_k\bm C_k^*$ to $\bm C_k^*$. These columns together form a basis. For the second, transform $\bm K_k$ by stacking $\bm J_k$ above $\bm C_k$. The transformation has determinant of modulus $1/|\det\bm X_{p,k}|$, and the Schur complement of $\bm M_k$ is $(\bm X_k^*\bm K_k^{-1}\bm X_k)^{-1}$.

Let $n=dt+2$, $r=n-d-1$ and $Z_{\rm res}=\sum_{k=0}^{d-1}\|\bm a_k\|_2^2$. For $Z_{\rm res}>0$, the objective in Equation~\eqref{gammahat} becomes
\[
 r\log(Z_{\rm res}/r)+
 \sum_{k=0}^{d-1}\{\log\det\bm M_k+2\log|\det\bm X_{p,k}|\}.
\]
The pivot terms are constant in $\gamma$ for a given design. The log determinant of $\bm M_k$ is twice the sum of the logarithms of the diagonal entries of $\bm A_k$.

For leave-one-out prediction we delete individual coalitions, not Fourier coefficients. Full rank persists after each deletion: for any full orbit $\mathcal O$ of coalitions of size $s$,
\[
 \sum_{S\in\mathcal O}\bm f(S)
 =(d-s)\bm f(\emptyset)+s\bm f(\mathbb U).
\]
Each player occurs in exactly $s$ coalitions, and $0<s<d$, so this relation recovers any deleted trend row, including either endpoint.

Put $\bm v_k=\bm P_k\bm z_k$ and $h_a=d^{-1}\sum_{k=0}^{d-1}(\bm P_k)_{aa}$. Since every entry of $\bm U$ has squared modulus $1/d$, $h_a$ is the common diagonal entry of $\bm P_\gamma$ on orbit $a$. Parseval's identity gives the sum of squared entries of $\bm P_\gamma\bm V_D$ on that orbit. Thus at the final fit, Equation~\eqref{eq:sigmahat_loocv} is
\[
 \hat\sigma_{\rm LOOCV}^2
 =\frac1n\left\{\sum_{a=1}^{t}\frac{\sum_{k=0}^{d-1}|(\bm v_k)_a|^2}{h_a}
 +\sum_{j\in\{-,+\}}\frac{|(\bm v_0)_j|^2}{(\bm P_0)_{jj}}\right\},
\]
where $-$ and $+$ index the empty and full coalitions. We obtain the required diagonals as squared column norms of $\bm A_k^{-1}\bm C_k$.

\paragraph{Small correlation parameters.}
For $a=\sqrt{12d}\,\gamma\le1$, direct subtraction of nearly equal Mat\'{e}rn correlations can lose precision. With $u=j/d$ and $x=a\sqrt u$, we use
\[
 \widetilde r_j=1-u/2+u^{3/2}\phi(x),\qquad
 \phi(x)=\{(1+x)e^{-x}-1+x^2/2\}/x^3,\qquad \phi(0)=1/3,
\]
evaluating $\phi$ by its Taylor polynomial of degree 20. For the exact function, $r_j-a^3\widetilde r_j$ is affine in $u$. Since $u=\{d-(\bm x^S)'\bm x^T\}/(2d)$, we have $\bm R-a^3\widetilde{\bm R}=\bm F\bm H\bm F'$ for a matrix $\bm H$. Residual contrasts and prediction errors that reproduce the trend eliminate this term. The posterior mean and profiled REML objective are unchanged; multiplying the transformed unit-scale covariance by $a^3$ and dividing the fitted process variance by $a^3$ restores the original scales.

\section{Initialization and Computational Cost of ABCDS}
\label{supp-sec:supp_algorithm_cost}\label{supp-sec:supp_algorithm}

\subsection{Initialization and fitting schedule}

We draw each coalition size uniformly from $\{1,\ldots,d-1\}$ and sample its members without replacement. We retain the first representative of each length-$d$ orbit. A pair gives full rank if it covers every nonzero frequency (Section~\ref{supp-subsec:supp_design_proofs}).

We draw the first representative uniformly from those that admit a full-rank pair. For the second we sample up to $s$ remaining representatives without replacement and retain those giving full rank. If none qualify, we check the remaining pool. We minimize the common variance of the two-orbit design with both endpoints at $\gamma_0$. Subsequently we draw up to $s$ unused representatives without replacement at each step and maximize the gain in Equation~\eqref{eq:batch_gain}. Ties are resolved in sampling order.

We use $\gamma_0=0.1$, $500$ proposed rows before filtering, $s=40$ and $m=d-1$. The fitting stages $\mathcal T$ are obtained by rounding down $\min(10,m-1)$ equally spaced points from $2$ to $m$, including both endpoints when $m>2$. At these stages we minimize the REML objective over $[0.001,1]$ and retain the factors at the fitted value. If the observed values follow the affine trend exactly, we retain the current value of $\gamma$, initially $\gamma_0$. If the final scale estimate is degenerate, we report only the point estimates. Across the 350 ABCDS runs, no fit had zero residuals and no second scan was needed. In the four synthetic games, each fit used at most 29 objective evaluations, including the final check.

\subsection{Cumulative cost}

Let $P$ count proposed rows before filtering and $q_t$ candidates scored at step $t\ge 2$. Let $J_t$ count REML evaluations at $t\in\mathcal T$, including the final check. Assume the pool admits a full-rank initial pair and suffices to complete the design. We exclude coalition evaluations.

\paragraph{Preparation.}
Checking shifts and frequency supports takes $O(Pd^2)$ arithmetic operations. For row $b$, the Fourier coefficient at frequency $k$ vanishes if and only if the cyclotomic polynomial of order $h=d/\gcd(k,d)$ divides $\sum_{j=0}^{d-1}b_j x^j$. One division per order suffices, costing $O(d\sum_{h\mid d}\varphi(h))=O(d^2)$ per row since the degrees $\varphi(h)$ sum to $d$. Dividing $x^h-1$ by the factors for proper divisors gives all these polynomials in $O(\sum_{h\mid d}h^2)=O(d^2)$ operations. Pairwise comparisons and rank checks take $O(dP^2)$, including the pool scans. Writing the design costs $O(md^2)$.

\paragraph{Batch selection and fitting.}
Write $\ell=\log(2d)$. Circular cross-correlation gives the distances between one base row and all shifts of another. A lookup and Fourier transform then give the correlation spectrum, for a total of $O(d\ell)$ operations per pair. At step $t$, a candidate requires at most $t$ pair spectra and one triangular solve of order at most $t$ per nonzero frequency. Scoring a candidate and adding the selected orbit each cost $O(a_t)$, where $a_t=d(t\ell+t^2)$. This also covers direct scoring at $t=2$.

A REML evaluation requires at most $t^2$ pair spectra and $d$ factorizations of order at most $t$. Its cost is $O(b_t)$, where $b_t=d(t^2\ell+t^3)$, including the $O(d)$ lookup table in Equation~\eqref{eq:lambda_lookup}. The final evaluation supplies the factors for subsequent predictions.

\paragraph{Posterior inference and total cost.}
The leave-one-out calculation solves at most $m+2$ triangular systems per frequency, at a cost of $O(dm^3)$. Inverse transforms give the posterior mean and the first column of the circulant posterior covariance. Writing out the covariance costs $O(d^2)$.

Combining these costs gives
\begin{equation}\label{supp-eq:abcds_total_cost}
 \mathcal C_{\rm ABCDS}=O\!\left(
 Pd^2+dP^2+md^2+d^2+
 \sum_{t=2}^{m}(q_t+1)a_t+\sum_{t\in\mathcal T}J_t b_t+dm^3
 \right).
\end{equation}
The extra unit in $q_t+1$ accounts for adding the selected orbit. A full scan at $t=2$ costs $O(Pd\ell)$, covered by $O(Pd^2)$. For $t\ge3$, $q_t\le s$. Suppose $P=O(m)$ and both $s$ and $\sum_{t\in\mathcal T}J_t$ are bounded. Since $\sum_{t=2}^m a_t=O(b_m)$ and $2m\ell\le m^2+\ell^2=O(m^2+d)$,
\[
 \mathcal C_{\rm ABCDS}=O(md^2+dm^2\ell+dm^3)=O(md^2+dm^3)=O(nd+n^3/d^2).
\]
Processing candidates in groups of bounded size requires $O(dP+dm^2+d^2)$ working storage for the pool, pairwise distances, factors and output.

\section{Supplementary Synthetic Experiments}\label{supp-sec:supp_experiments_stagefour}
\subsection{Fixed games and exact references}\label{supp-subsec:supp_fixed_games}
With $d=20$ and seed 2026, the three weighted games use
\[
\begin{split}
w={}&(10,10,50,50,90,90,0,0,0,86,\\
&18,3,64,37,47,8,38,65,36,84),
\end{split}
\]
so that $\sum_iw_i=786$ and the Voting quota is $q=393$. For Glove,
\[
\begin{split}
L&=\{1,2,5,6,10,12,13,14,17,19\},\\
R&=\{3,4,11,15,16,18,20\},\qquad Z=\{7,8,9\}.
\end{split}
\]
In all four games, players 1--6 form three symmetric pairs and players 7--9 are dummies. We drew the remaining weights or types once. We computed exact references by dynamic programming over size and weight for SquareRoot and Voting, and by counting coalitions for Airport and Glove. We use them only for assessment. The budget counts each endpoint once and each nonendpoint request, including repeats.

\subsection{ShaplEIG implementation}\label{supp-subsec:supp_shapleig}
We implemented ShaplEIG \citep{RFM2026} in SciPy following commit \texttt{d52c09e2}. Each repetition starts with 21 distinct coalitions, including both endpoints, and a disjoint pool of 1,024 candidates. The sampler uses uniform weights on coalition sizes and pairs coalitions with their complements. ShaplEIG selects 361 coalitions from this pool, one at a time, without replacement.

We standardize the observed responses and rescale the observation variance ($10^{-6}$ on the original scale) accordingly. We estimate the Hamming kernel parameters by maximizing the posterior density with L-BFGS-B, allowing up to five attempts of 200 iterations each. We retain the first successful fit with a finite objective. We reran 24 of the 200 simulations with their original seeds to apply this rule. All 200 enter the analysis.

With acquisition indices starting at zero, we refit at every step from 0 to 63, every eighth step from 64 to 191, and every sixteenth step from 192 to 360. A final fit after the last acquisition brings the total to 92 fits per repetition. Between fits, we retain the kernel parameters and use all observations to update the response standardization and the posterior.

\subsection{Point estimates and interval scores}\label{supp-subsec:supp_sim_summaries}
In main-text Table~\ref{tab:sim_mae_stagefour}, ABCDS and its two variants start each run with the same candidate pool and the same 42 observations (both endpoints and two batches). Each rule then samples 40 candidates from its remaining pool at each step. The first variant draws one candidate uniformly at random. The second uses the same variance criterion as ABCDS in main-text Equation~\eqref{eq:batch_gain} but retains the initial estimate of $\gamma$ throughout batch selection. It therefore chooses the same third batch as ABCDS. All three refit the model using their own 382 observations.

Table~\ref{supp-tab:supp_sim_mae} gives standard errors (SEs) based on 50 paired differences for each variant. For ShaplEIG, which uses independent random draws, the SE is $\{(s_A^2+s_S^2)/50\}^{1/2}$, where $s_A$ and $s_S$ are the sample SDs of MAE for ABCDS and ShaplEIG.

\begin{table}[!htbp]
\centering

\caption{MAE distributions and mean differences over 50 runs. Differences are ABCDS minus the comparator. Wins count pairs in which ABCDS has the lower MAE or 95\% interval score.}
\label{supp-tab:supp_sim_mae}
\begingroup\normalsize
\setlength{\tabcolsep}{2.0pt}
\begin{tabular*}{\linewidth}{@{\extracolsep{\fill}}lrrrrrrrr@{}}
\toprule
& \multicolumn{2}{c}{SquareRoot} & \multicolumn{2}{c}{Voting} & \multicolumn{2}{c}{Airport} & \multicolumn{2}{c}{Glove} \\
\cmidrule(lr){2-3}\cmidrule(lr){4-5}\cmidrule(lr){6-7}\cmidrule(lr){8-9}
Method & Median & Max & Median & Max & Median & Max & Median & Max \\
\midrule
ABCDS & 0.0298 & 0.0642 & 0.0172 & 0.0362 & 0.5167 & 0.8232 & 0.0206 & 0.0280 \\
LS & 0.0587 & 0.0890 & 0.0305 & 0.0426 & 0.9112 & 1.3476 & 0.0491 & 0.0820 \\
SRS & 0.2118 & 0.2851 & 0.0350 & 0.0513 & 1.9240 & 2.7267 & 0.0585 & 0.1040 \\
KernelSHAP & 0.4832 & 0.6468 & 0.0273 & 0.0388 & 3.9729 & 5.3252 & 0.0495 & 0.0976 \\
Unbiased-KS & 1.0209 & 1.4924 & 0.0727 & 0.1088 & 2.1076 & 3.1035 & 0.3105 & 0.4503 \\
TMCS & 0.2024 & 0.2860 & 0.0244 & 0.0318 & 1.1788 & 1.7494 & 0.0576 & 0.1409 \\
ShaplEIG & 0.0307 & 0.6214 & 0.0290 & 0.0512 & 0.2579 & 4.7332 & 0.0216 & 0.1637 \\
\midrule
Random batches & 0.1082 & 0.1770 & 0.0174 & 0.0388 & 1.4897 & 2.5342 & 0.0308 & 0.0465 \\
Initial $\hat\gamma$ & 0.0321 & 0.0717 & 0.0441 & 0.0708 & 0.6081 & 0.8818 & 0.0224 & 0.0330 \\
\bottomrule
\end{tabular*}\par\bigskip
\setlength{\tabcolsep}{2.1pt}
\begin{tabular*}{\linewidth}{@{\extracolsep{\fill}}lrlrrrr@{}}
\toprule
\multicolumn{2}{c}{ABCDS vs.\ ShaplEIG} & \multicolumn{5}{c}{Paired comparisons with ABCDS variants} \\
\cmidrule(lr){1-2}\cmidrule(lr){3-7}
Game & MAE (SE) & Batch rule & MAE (SE) & Wins & 95\% score (SE) & Wins \\
\midrule
SquareRoot & $-0.02450$ & Random & $-0.07485$ (0.00635) & 46 & $-1.04399$ (0.12634) & 49 \\
 & (0.01599) & Initial $\hat\gamma$ & $-0.00441$ (0.00189) & 29 & $-0.05738$ (0.01672) & 40 \\
\addlinespace[3pt]
Voting & $-0.01186$ & Random & $-0.00082$ (0.00110) & 27 & $-0.00406$ (0.01052) & 33 \\
 & (0.00117) & Initial $\hat\gamma$ & $-0.02236$ (0.00233) & 43 & $-0.30677$ (0.03617) & 43 \\
\addlinespace[3pt]
Airport & $0.11073$ & Random & $-0.90765$ (0.08077) & 48 & $-12.45009$ (1.65006) & 50 \\
 & (0.10972) & Initial $\hat\gamma$ & $-0.07322$ (0.02060) & 35 & $-0.20663$ (0.10772) & 33 \\
\addlinespace[3pt]
Glove & $-0.00397$ & Random & $-0.00995$ (0.00104) & 45 & $-0.05653$ (0.00701) & 45 \\
 & (0.00302) & Initial $\hat\gamma$ & $-0.00137$ (0.00076) & 28 & $-0.00563$ (0.00595) & 29 \\
\bottomrule
\end{tabular*}
\endgroup
\end{table}

Updating $\gamma$ yielded the largest relative reduction in mean MAE in Voting. In 35 of the 50 runs, the initial estimate of $\gamma$ was within $10^{-5}$ of the upper bound of 1. Updating $\gamma$ lowered MAE in all 35 runs, from an average of 0.0491 to 0.0186.

For a marginal interval $[l,u]$ at nominal level $1-\alpha$ and exact contribution $\phi$, we use the interval score of \citet{GR2007},
\[
 \operatorname{IS}_{\alpha}(l,u;\phi)
   =u-l+\frac{2}{\alpha}\{(l-\phi)_++(\phi-u)_+\},\qquad x_+=\max(x,0).
\]
ABCDS and ShaplEIG give credible intervals. For Unbiased-KS we use asymptotic normal intervals based on 190 independent complementary pairs and the covariance estimator in Supplementary Algorithm~3 of \citet{CL2021}. No method requires extra evaluations.

We average coverage indicators, widths, and scores over the 20 players in each run. Table~\ref{supp-tab:supp_sim_intervals} reports the mean and SE (sample SD divided by $\sqrt{50}$) of these 50 averages.

\begin{table}[!htbp]
\centering

\caption{Mean (SE) of marginal interval summaries. Levels and coverage are in percent. Widths and scores are in the original game units.}
\label{supp-tab:supp_sim_intervals}
\begingroup\normalsize

\setlength{\tabcolsep}{3pt}
\begin{tabular*}{\linewidth}{@{\extracolsep{\fill}}lrlrrr@{}}
\toprule
Game & Level & Method & Coverage & Width & Score \\
\midrule
SquareRoot & 80 & ABCDS & 90.7 (1.07) & 0.1434 (0.0013) & 0.1737 (0.0048) \\
 &  & ShaplEIG & 96.0 (2.05) & 0.2052 (0.0141) & 0.3393 (0.1036) \\
 &  & Unbiased-KS & 76.9 (1.41) & 3.0365 (0.0111) & 4.4040 (0.1124) \\
\addlinespace[2.5pt]
 & 90 & ABCDS & 95.0 (0.88) & 0.1841 (0.0016) & 0.2168 (0.0070) \\
 &  & ShaplEIG & 97.1 (1.89) & 0.2634 (0.0181) & 0.4799 (0.1653) \\
 &  & Unbiased-KS & 87.4 (0.99) & 3.8973 (0.0143) & 5.2401 (0.1672) \\
\addlinespace[2.5pt]
 & 95 & ABCDS & 97.2 (0.64) & 0.2194 (0.0020) & 0.2602 (0.0111) \\
 &  & ShaplEIG & 97.5 (1.70) & 0.3138 (0.0216) & 0.6659 (0.2634) \\
 &  & Unbiased-KS & 93.1 (0.78) & 4.6439 (0.0170) & 6.0771 (0.2469) \\
\midrule
Voting & 80 & ABCDS & 71.8 (1.88) & 0.0494 (0.0006) & 0.0837 (0.0043) \\
 &  & ShaplEIG & 25.7 (1.05) & 0.0150 (0.0005) & 0.2524 (0.0080) \\
 &  & Unbiased-KS & 80.7 (1.32) & 0.2391 (0.0007) & 0.3307 (0.0087) \\
\addlinespace[2.5pt]
 & 90 & ABCDS & 84.0 (1.51) & 0.0634 (0.0008) & 0.1012 (0.0062) \\
 &  & ShaplEIG & 29.5 (1.15) & 0.0192 (0.0007) & 0.4648 (0.0154) \\
 &  & Unbiased-KS & 90.0 (1.07) & 0.3069 (0.0009) & 0.3978 (0.0121) \\
\addlinespace[2.5pt]
 & 95 & ABCDS & 89.2 (1.26) & 0.0755 (0.0009) & 0.1196 (0.0092) \\
 &  & ShaplEIG & 32.0 (1.14) & 0.0229 (0.0008) & 0.8682 (0.0297) \\
 &  & Unbiased-KS & 94.6 (0.68) & 0.3656 (0.0010) & 0.4588 (0.0177) \\
\bottomrule
\end{tabular*}
\endgroup
\end{table}

\begin{table}[!htbp]
\ContinuedFloat
\centering
\caption[]{Marginal interval summaries (continued).}
\begingroup\normalsize
\setlength{\tabcolsep}{3pt}
\begin{tabular*}{\linewidth}{@{\extracolsep{\fill}}lrlrrr@{}}
\toprule
Game & Level & Method & Coverage & Width & Score \\
\midrule
Airport & 80 & ABCDS & 90.5 (0.82) & 2.2369 (0.0177) & 2.5438 (0.0441) \\
 &  & ShaplEIG & 77.3 (2.47) & 0.6984 (0.0199) & 2.6623 (1.1238) \\
 &  & Unbiased-KS & 77.0 (1.54) & 6.2488 (0.0429) & 9.3656 (0.2857) \\
\addlinespace[2.5pt]
 & 90 & ABCDS & 96.4 (0.57) & 2.8710 (0.0227) & 3.0903 (0.0559) \\
 &  & ShaplEIG & 84.2 (2.51) & 0.8964 (0.0256) & 4.4375 (2.2709) \\
 &  & Unbiased-KS & 87.4 (1.13) & 8.0203 (0.0550) & 11.5236 (0.4382) \\
\addlinespace[2.5pt]
 & 95 & ABCDS & 98.5 (0.41) & 3.4210 (0.0271) & 3.5836 (0.0720) \\
 &  & ShaplEIG & 90.9 (2.75) & 1.0682 (0.0305) & 7.7056 (4.5717) \\
 &  & Unbiased-KS & 92.5 (0.91) & 9.5568 (0.0656) & 13.9030 (0.7324) \\
\midrule
Glove & 80 & ABCDS & 81.8 (1.40) & 0.0695 (0.0010) & 0.0928 (0.0023) \\
 &  & ShaplEIG & 73.1 (1.67) & 0.0577 (0.0018) & 0.1275 (0.0229) \\
 &  & Unbiased-KS & 80.1 (1.30) & 1.0260 (0.0035) & 1.3917 (0.0322) \\
\addlinespace[2.5pt]
 & 90 & ABCDS & 91.3 (1.16) & 0.0891 (0.0013) & 0.1101 (0.0031) \\
 &  & ShaplEIG & 83.1 (1.65) & 0.0740 (0.0024) & 0.1727 (0.0395) \\
 &  & Unbiased-KS & 90.9 (0.84) & 1.3169 (0.0046) & 1.6760 (0.0438) \\
\addlinespace[2.5pt]
 & 95 & ABCDS & 95.5 (0.86) & 0.1062 (0.0015) & 0.1278 (0.0040) \\
 &  & ShaplEIG & 89.2 (1.54) & 0.0882 (0.0028) & 0.2406 (0.0682) \\
 &  & Unbiased-KS & 94.3 (0.67) & 1.5692 (0.0054) & 1.9410 (0.0603) \\
\bottomrule
\end{tabular*}
\endgroup
\end{table}

\paragraph{Choice of process scale.}
To assess the effect of the leave-one-out scale estimate, we replaced it with the REML estimate at the same design, fitted $\gamma$, and posterior mean. At the 95\% level, the mean score increased by 0.0478 (paired SE 0.0076) in SquareRoot, 0.0025 (0.0006) in Voting, and 0.5298 (0.0413) in Airport. In Glove the two scales gave nearly identical scores (difference $-0.00003$, SE 0.00044).

\FloatBarrier
\subsection{Symmetric and dummy players}\label{supp-subsec:empirical_axioms}
For repetition $r$, we average the absolute differences within the three designated pairs and the absolute estimates for the three dummy players:
\[
\Delta_{\rm sym}^{(r)}
=\frac{1}{3}\sum_{k=1}^{3}
\left|\widehat\Phi_{2k-1}^{(r)}-\widehat\Phi_{2k}^{(r)}\right|,
\qquad
\Delta_{\rm dummy}^{(r)}
=\frac{1}{3}\sum_{j=7}^{9}\left|\widehat\Phi_j^{(r)}\right|.
\]
Table~\ref{supp-tab:empirical_axioms} reports the means and SEs over the 50 ABCDS repetitions. Dividing each mean by the corresponding total game value gives the percentages in the main text.

\begin{table}[!htbp]
\centering

\caption{Mean (SE) of the ABCDS discrepancies in game units. Total value is $v(\mathbb U)-v(\emptyset)$.}
\label{supp-tab:empirical_axioms}
\begingroup\normalsize
\begin{tabular*}{\linewidth}{@{\extracolsep{\fill}}lrrr@{}}
\toprule
Game & Total value & $\Delta_{\rm sym}$ & $\Delta_{\rm dummy}$ \\
\midrule
SquareRoot & 28.0357 & 0.0166 (0.0013) & 0.0777 (0.0040) \\
Voting & 1.0000 & 0.0213 (0.0014) & 0.0192 (0.0015) \\
Airport & 90.0000 & 0.5526 (0.0279) & 0.8130 (0.0460) \\
Glove & 7.0000 & 0.0259 (0.0016) & 0.0239 (0.0016) \\
\bottomrule
\end{tabular*}
\endgroup
\end{table}

Equal posterior variances in Theorem~\ref{thm:equal_variance} need not imply identical coverage across players. In SquareRoot, for instance, the 95\% intervals from ABCDS cover 123 of 150 dummy-player contributions and 849 of 850 other contributions. In Voting, the corresponding counts are 135 of 150 and 757 of 850. For ShaplEIG in Voting, coverage is 94.7\% for dummy players and 20.9\% for the others.

\subsection{Computational overhead}\label{supp-subsec:supp_cost_scenarios}
We compared reconstruction of the full inverse from Fourier blocks with the spectral updates in main-text Section~\ref{subsec:dft_accel}. We timed both from pool generation through posterior inference, excluding coalition evaluations. We ran them serially on the same logical CPU under Windows 11 (Python 3.12.10, NumPy 2.3.5, SciPy 1.17.0), in double precision with one thread each for BLAS and OpenMP. We excluded one warm-up per implementation, matched seeds, and alternated the run order.

To vary the dimension while keeping the form of the game fixed, we used the benchmark $v(S)=(\sum_{i\in S} w_i)^{1/2}$ with $w_i=1+\{(37i+11)\bmod 100\}$, $i=1,\ldots,d$. At each dimension we used five seeds (42001--42005) and $d(d-1)+2$ evaluations. For the four fixed games, we timed repetitions 0 and 1. The ratios in Table~\ref{supp-tab:supp_sim_overhead} compare the two complete implementations, each following its own sequence of batch choices.

\begin{table}[!htbp]
\centering

\caption{Mean algorithmic overhead in seconds (sample SD). The last column gives the ratio of the two unrounded means (full inverse to spectral updates).}
\label{supp-tab:supp_sim_overhead}
\begingroup\normalsize
\setlength{\tabcolsep}{4pt}
\begin{tabular*}{\linewidth}{@{\extracolsep{\fill}}lrrrrrr@{}}
\toprule
Game & $d$ & Budget & Runs & Full inverse & Spectral updates & Ratio \\
\midrule
Benchmark & 20 & 382 & 5 & 10.7312 (0.7488) & 0.0660 (0.0068) & 162.7 \\
 & 30 & 872 & 5 & 43.7343 (1.1730) & 0.1306 (0.0131) & 334.9 \\
 & 45 & 1982 & 5 & 223.9779 (3.7705) & 0.3095 (0.0203) & 723.6 \\
\midrule
SquareRoot & 20 & 382 & 2 & 10.5165 (0.3071) & 0.0637 (0.0042) & 165.0 \\
Voting & 20 & 382 & 2 & 11.1796 (0.3552) & 0.0653 (0.0034) & 171.3 \\
Airport & 20 & 382 & 2 & 10.1697 (0.5568) & 0.0646 (0.0042) & 157.5 \\
Glove & 20 & 382 & 2 & 11.5453 (1.1214) & 0.0762 (0.0032) & 151.5 \\
\bottomrule
\end{tabular*}
\endgroup
\end{table}

At a fixed evaluation budget, the total cost for an assumed cost $c$ per evaluation is $H+B_{\mathrm{eval}}c$, where $H$ denotes the measured overhead in the same units. The main-text example uses seconds and compares $H$ with $382c$ for $c=0.1$.

\FloatBarrier
\section{Local Feature Attribution on Ames}\label{supp-sec:ames_stagefive}
Which features explain the predicted price of a particular house? The Ames housing dataset \citep{DD2011} records residential sales in Ames, Iowa, from 2006 to 2010. We use a 50-tree random forest fitted to a processed dataset with 1,067 observations and $d=45$ features.

The forest $f$ predicts a sale price of $200{,}268.00$ for the target house $\bm x_t$ and $164{,}871.08$ for a baseline input $\bm x_b$. To attribute the difference to individual features, we start from the baseline and replace features in $S$ by their values for the target house. The resulting baseline-Shapley game \citep{SN2020} is
\begin{equation}\label{supp-eq:ames_value_stagefive}
v(S)=f(\bm x_{t;S}:\bm x_{b;S^c})-f(\bm x_b).
\end{equation}
With the forest and inputs fixed, each method uses 1,982 evaluations.

\begin{figure}[!htbp]
\centering
\includegraphics[width=.97\linewidth]{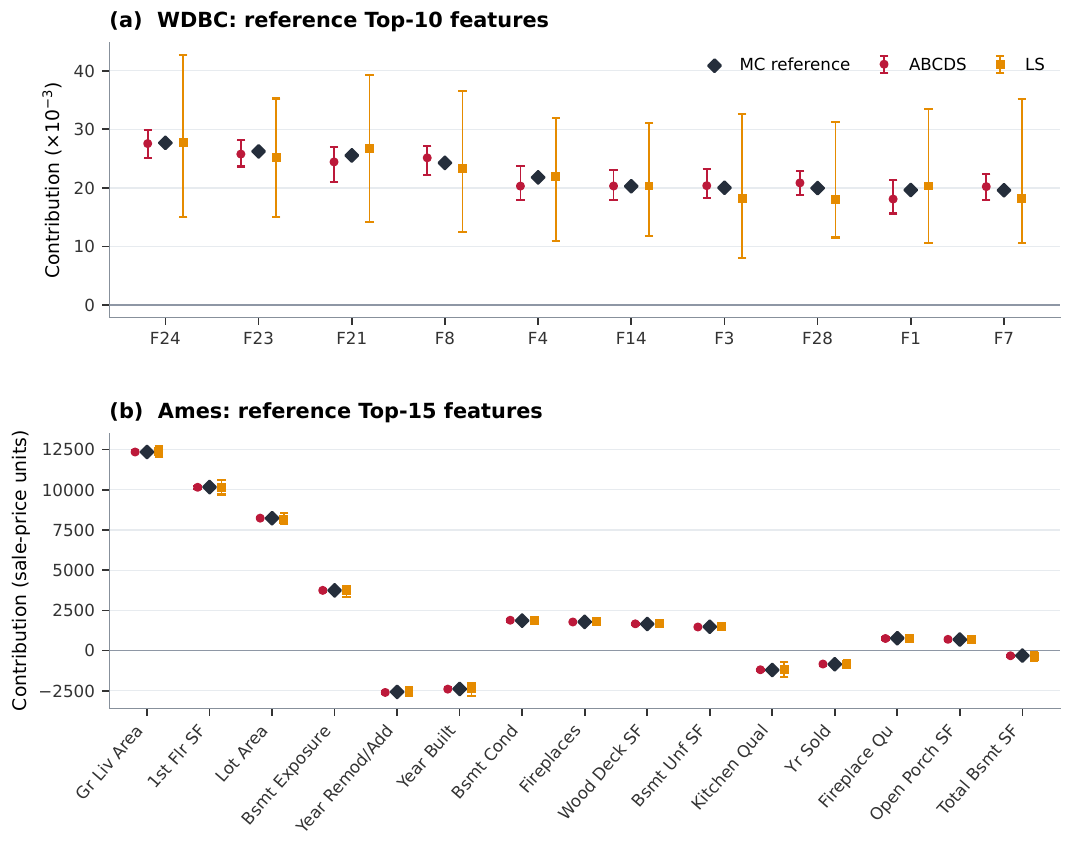}

\caption{Signed contributions in decreasing order of absolute SRS reference value (diamonds). Markers and bars show medians and 5th--95th percentiles over 50 repetitions.}
\label{supp-fig:feature_profiles_stagefive}
\alttext{For the leading features in WDBC and Ames, the median contributions from both ABCDS and LS closely follow the reference values. The 5th--95th percentile ranges are generally narrower for ABCDS, especially on WDBC.}
\end{figure}

Three features account for 86.9\% of the predicted difference of $35{,}396.92$. In the SRS reference, above-ground living area, first-floor area, and lot size contribute approximately $12{,}354$, $10{,}168$, and $8{,}235$, respectively. The year of remodeling and the year of construction partly offset these contributions (Figure~\ref{supp-fig:feature_profiles_stagefive}). ABCDS ranks the three leading features in this order in all 50 repetitions.

\begin{figure}[!htbp]
\centering
\includegraphics[width=.97\linewidth]{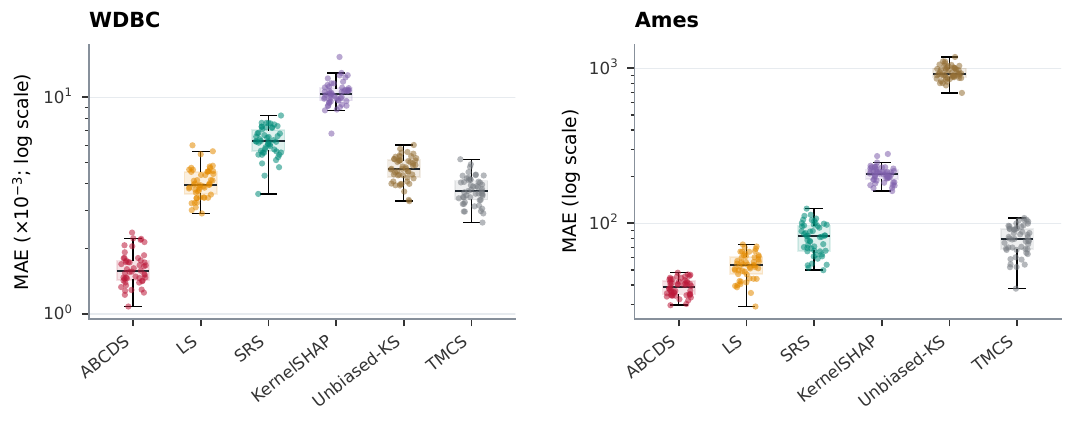}

\caption{MAE over 50 repetitions on WDBC and Ames. Each dot represents one repetition. The vertical axes are logarithmic.}
\label{supp-fig:real_mae_stagefive}
\alttext{ABCDS has the lowest median MAE on both datasets. On WDBC, every ABCDS error falls below the smallest error of any other method; on Ames, the ABCDS and LS distributions overlap.}
\end{figure}

Across the 45 features, ABCDS reduces mean MAE by 27.3\% relative to LS, the strongest baseline (Table~\ref{supp-tab:ames_results}). ABCDS and LS recover 98.0\% and 97.5\% of the reference Top-15 set on average. ABCDS recovers the entire ordered list in 16 of 50 repetitions, compared with three for LS. Figure~\ref{supp-fig:real_mae_stagefive} shows the error distributions for both feature attribution studies.

\clearpage

\clearpage
\begin{table}[!htbp]
\centering

\caption{Shapley estimation error in sale-price units and Top-15 recovery on Ames. Kendall's $\tau$ measures agreement within the reference set. Exact order requires the entire ordered list.}
\label{supp-tab:ames_results}
\begingroup\normalsize
\setlength{\tabcolsep}{3pt}
\begin{tabular*}{\linewidth}{@{\extracolsep{\fill}}lrrrrr@{}}
\toprule
Method & Mean MAE & SD & Overlap (\%) & Mean $\tau$ & Exact order (\%) \\
\midrule
ABCDS & \textbf{38.81} & \textbf{4.70} & \textbf{98.0} & \textbf{0.990} & \textbf{32} \\
LS & 53.41 & 9.95 & 97.5 & 0.953 & 6 \\
SRS & 81.50 & 18.34 & 96.7 & 0.918 & 0 \\
KernelSHAP & 208.13 & 24.18 & 90.7 & 0.913 & 0 \\
Unbiased-KS & 935.36 & 94.68 & 62.3 & 0.637 & 0 \\
TMCS & 79.52 & 16.68 & 96.8 & 0.922 & 0 \\
\bottomrule
\end{tabular*}
\endgroup
\end{table}

\clearpage

\setlength{\parskip}{4pt plus 1pt}
\setlength{\intextsep}{9pt plus 1pt minus 1pt}
\setlength{\textfloatsep}{12pt plus 1pt minus 1pt}
\section{Application Settings and Additional Results}\label{supp-sec:supp_applications_stagefive}
\subsection{Feature attribution on WDBC and Ames}\label{supp-subsec:supp_application_settings}
For both studies we hold the data and coalition value function fixed across the 50 repetitions. For WDBC, we fit a decision tree with random seed 42 for each coalition. Features outside the coalition are set to their reference values in the training data only. The feature labels in Figure~\ref{supp-fig:feature_profiles_stagefive}(a) follow the order of the 30 input columns. For Ames, we evaluate the fitted forest on the mixed inputs in Equation~\eqref{supp-eq:ames_value_stagefive} without refitting.

The SRS references for WDBC and Ames average marginal contributions over 27,000 and 91,125 random permutations, respectively. We use the same reference vector for all methods and repetitions within each study. The standard errors below describe variation across repetitions conditional on that reference.

For WDBC and Ames, we rank features by decreasing absolute contribution, breaking ties in column order. Let $\widehat A_k$ and $A_k$ denote the estimated and reference sets of leading features. We measure overlap by $|\widehat A_k\cap A_k|/k$, taking $k=10$ for WDBC and $k=15$ for Ames. Complete recovery requires $\widehat A_k=A_k$. In Ames we also compare the order of the features in $A_{15}$ using Kendall's $\tau$ and count exact matches of the two ordered lists.

Table~\ref{supp-tab:supp_real_mae} supplements the mean errors with medians and maxima. Table~\ref{supp-tab:supp_real_intervals} reports the fraction of fixed SRS reference estimates covered by the ABCDS marginal intervals and their mean width. We first average across features within each repetition and then compute means and standard errors across the 50 repetitions.

\begin{table}[!htbp]
\centering

\caption{Median and maximum MAE over 50 repetitions. WDBC uses units of $10^{-3}$; Ames uses sale-price units.}
\label{supp-tab:supp_real_mae}
\begingroup\normalsize
\begin{tabular}{lrrrr}
\toprule
& \multicolumn{2}{c}{WDBC} & \multicolumn{2}{c}{Ames} \\
\cmidrule(lr){2-3}\cmidrule(lr){4-5}
Method & Median & Max & Median & Max \\
\midrule
ABCDS & 1.576 & 2.374 & 38.809 & 47.996 \\
LS & 3.947 & 6.004 & 53.676 & 73.030 \\
SRS & 6.262 & 8.240 & 82.284 & 124.275 \\
KernelSHAP & 10.381 & 15.352 & 207.789 & 280.028 \\
Unbiased-KS & 4.675 & 6.023 & 919.303 & 1182.938 \\
TMCS & 3.688 & 5.175 & 79.516 & 108.137 \\
\bottomrule
\end{tabular}
\endgroup
\end{table}

\begin{table}[!htbp]
\centering

\caption{ABCDS marginal intervals over 50 repetitions. Coverage is in percent and its SE in percentage points. Width and its SE use units of $10^{-3}$ for WDBC and sale-price units for Ames.}
\label{supp-tab:supp_real_intervals}
\begingroup\normalsize
\begin{tabular}{lrrrrr}
\toprule
Case & Nominal (\%) & Coverage & SE & Width & SE \\
\midrule
WDBC & 80 & 90.13 & 0.86 & 6.735 & 0.063 \\
WDBC & 90 & 96.27 & 0.57 & 8.645 & 0.081 \\
WDBC & 95 & 98.87 & 0.31 & 10.301 & 0.097 \\
Ames & 80 & 80.67 & 0.86 & 129.256 & 0.413 \\
Ames & 90 & 90.49 & 0.70 & 165.898 & 0.530 \\
Ames & 95 & 95.16 & 0.47 & 197.679 & 0.631 \\
\bottomrule
\end{tabular}
\endgroup
\end{table}

\FloatBarrier

\subsection{MNIST: group construction and prediction error}\label{supp-subsec:supp_mnist_setup}

We use a fixed pool of 2,250 training images and a separate set of 500 test images. For each of ten groupings we sample 186 training images per digit without replacement. We distribute them at random among 31 groups, each consisting of six sets of ten images, one per digit in each set. We randomly choose five groups and relabel one, two, three, four, and five sets, respectively. Within each selected set we draw a uniform permutation of the ten labels conditional on no label remaining in its original position. Thus exactly 150 labels change, but the frequency of each digit remains the same in every group.

We scale pixel intensities to $[0,1]$ and average them within each nonoverlapping $4\times4$ block of a $28\times28$ image to obtain 49 predictors. Let $\bm X_S$ collect these predictors and a column of ones for the images in coalition $S$. Each row of $\bm Y_S$ is the indicator vector of the observed digit minus the vector with all entries equal to $0.1$. With the intercept in the last row, we estimate the coefficient matrix by
\[
 \widehat{\bm W}_S=\left\{\bm X_S'\bm X_S+
 \operatorname{diag}(10\bm I_{49},0)\right\}^{-1}\bm X_S'\bm Y_S.
\]
We obtain the cross-products by adding the corresponding matrices for the groups in $S$. The test error in main-text Equation~\eqref{eq:mnist_value_stagefive} is $\|\bm Y_{\rm test}-\bm X_{\rm test}\widehat{\bm W}_S\|_F^2$, using the same centering for the test responses. The uniform prediction corresponds to the zero vector after centering.

\subsection{MNIST: reference Shapley values}\label{supp-subsec:supp_mnist_reference}

For each grouping, we compute a reference vector independently of the six methods. For group $i$, let $\Delta_{ik}$ denote its mean marginal contribution over all size-$k$ coalitions that exclude $i$. Its Shapley value is the average of $\Delta_{ik}$ over $k=0,\ldots,30$. We enumerate the coalitions needed for $k=0,1,2,3,29,30$.

For each remaining $(i,k)$, we place the other 30 groups in a uniformly random order on a circle. Starting at each of the 30 positions, we take the next $k$ groups, including the starting group, and compute the marginal contribution of $i$. Each window is a uniform size-$k$ subset, so the average over the 30 windows is unbiased for $\Delta_{ik}$. We draw independent orders for different pairs $(i,k)$.

We repeat the sampling 20 times. Each repetition combines the sampled and enumerated strata into a complete Shapley vector. We average these 20 vectors and estimate Monte Carlo standard errors from the variation across vectors, accounting for the overlap among windows within a circle. This calculation uses 966,954 coalition evaluations per grouping, separate from the 932 evaluations available to each method per run.

Across all 310 reference estimates, the mean and maximum Monte Carlo standard errors are $4.38\times10^{-6}$ and $8.23\times10^{-6}$. In all ten groupings, the first and last ten repetitions yield the same five groups with the lowest reference values, in exactly the same order. The smallest gap between the fifth and sixth contributions is $9.87\times10^{-5}$, with estimated standard error $6.58\times10^{-6}$ for the difference between those two groups.

\subsection{MNIST: rankings and label review}\label{supp-subsec:supp_application_summaries}

We rank the 31 groups by increasing Shapley value, breaking ties by group index. We compute Kendall's $\tau_b$ for the estimated and reference Shapley values of all 31 groups in each run. There are no ties, so the number of pairs ranked in the opposite order is $465(1-\tau_b)/2$. We also compare the first five groups in the two rankings. A set match requires the same five groups. An ordered match also requires agreement at each of the five positions. Both counts in main-text Table~\ref{tab:mnist_results} use all 50 runs.

To assess how well each ranking directs label review, we count the mislabeled images in the first five and the first six groups (300 and 360 images). The corresponding averages for the reference ranking are 146 and 150 out of 150 errors (Table~\ref{supp-tab:supp_mnist_full}).

For each method, we first average the five runs within each grouping. The reference ranking gives one observation per grouping. We report the mean across the ten groupings and its standard error, the sample standard deviation of the ten summaries divided by $\sqrt{10}$. These results are conditional on the image pool, test set and reference estimates.

\begin{table}[!htbp]
\centering

\captionsetup{font=small}
\caption{MNIST means (SEs) across ten groupings. The last two columns give the number of mislabeled images among the 300 or 360 reviewed. Each training set contains 150 labeling errors.}
\label{supp-tab:supp_mnist_full}
\begingroup\small
\setlength{\tabcolsep}{2pt}
\begin{tabular*}{\linewidth}{@{\extracolsep{\fill}}lrrrr@{}}
\toprule
& & & \multicolumn{2}{c}{Errors found} \\
\cmidrule(lr){4-5}
Method & MAE ($10^{-3}$) & $\tau_b$ & 300 images & 360 images \\
\midrule
ABCDS & 0.176 (0.012) & 0.959 (0.005) & 146.2 (1.6) & 149.8 (0.2) \\
LS & 0.766 (0.018) & 0.792 (0.009) & 146.0 (1.2) & 148.0 (1.0) \\
SRS & 5.627 (0.102) & 0.366 (0.011) & 128.6 (3.0) & 131.6 (2.5) \\
KernelSHAP & 12.966 (0.254) & 0.189 (0.020) & 74.2 (4.1) & 79.8 (5.3) \\
Unbiased-KS & 4.407 (0.084) & 0.387 (0.014) & 120.2 (3.0) & 127.4 (2.2) \\
TMCS & 5.657 (0.085) & 0.354 (0.007) & 132.2 (1.6) & 135.0 (1.0) \\
\midrule
Reference & --- & --- & 146.0 (1.6) & 150.0 (0.0) \\
\bottomrule
\end{tabular*}
\endgroup
\end{table}

Averaging the paired differences in MAE across the ten groupings gives a reduction of $0.590\times10^{-3}$ (SE $0.011\times10^{-3}$) for ABCDS relative to LS. The nominal 95\% marginal posterior intervals from ABCDS contain the reference estimates in 99.74\% of cases, with a mean width of 0.00310.

\FloatBarrier

\end{document}